\documentclass[%
 aip,
 amsmath,amssymb,
 reprint,%
]{revtex4-1}

\usepackage{graphicx, color}
\usepackage{dcolumn}
\usepackage{bm}

\usepackage[utf8]{inputenc}
\usepackage[T1]{fontenc}
\usepackage{mathptmx}
\usepackage{etoolbox}
\usepackage{hyperref}
\usepackage{amsmath}
\usepackage{algorithm}
\usepackage{algpseudocode}
\usepackage{multirow}
\usepackage{makecell}

\makeatletter
\def\@email#1#2{%
 \endgroup
 \patchcmd{\titleblock@produce}
  {\frontmatter@RRAPformat}
  {\frontmatter@RRAPformat{\produce@RRAP{*#1\href{mailto:#2}{#2}}}\frontmatter@RRAPformat}
  {}{}
}%
\makeatother

\begin{document}

\preprint{AIP/123-QED}

\title[Relaxation system approach in PINNs]{A relaxation system approach in Physics-Informed Neural Networks for hyperbolic conservation laws}
\author{Jorge F. Urbán}
\affiliation{Departament de Física Aplicada, Universitat d'Alacant, Ap. Correus 99, E-03080 Alacant, Spain}
\affiliation{Departamento de Matemáticas, Física y Ciencias
Tecnológicas, Universidad Cardenal Herrera-CEU, CEU
Universities, Valencia, Spain}
\email{jorgefrancisco.urban@ua.es}
\author{José A. Pons}%
\affiliation{Departament de Física Aplicada, Universitat d'Alacant, Ap. Correus 99, E-03080 Alacant, Spain}%

\date{\today}

\begin{abstract}
We investigate how the choice of numerical dissipation affects the ability of physics-informed neural networks (PINNs) to resolve discontinuous solutions of hyperbolic conservation laws. We develop a unified framework based on relaxation systems in which auxiliary variables approximate either the full physical fluxes or selected stress components, establishing a connection between PINNs and classical approximate Riemann solvers. Local wave-speed estimates determine the relaxation parameters, while a spatially varying relaxation time concentrates dissipation in compressive regions. Within this framework, we also introduce a novel two-dimensional extension of the stress-relaxation system of Bouchut et al. for ideal magnetohydrodynamics. Benchmarks spanning classical and relativistic hydrodynamics and ideal magnetohydrodynamics demonstrate that the proposed methods capture complex wave patterns and sharply resolve shocks and contact discontinuities. The multidimensional tests further reveal the importance of the underlying structure of the relaxation system. In particular, selectively relaxing the pressure and magnetic stress contributions to the physical fluxes improves the resolution of contact discontinuities and vortical structures compared with full flux relaxation, while requiring fewer auxiliary variables. Overall, these results demonstrate that relaxation-based PINNs can achieve solution accuracies competitive with those of classical numerical methods for the flows considered.
\end{abstract}

\maketitle

\section{Introduction}

Physics-Informed Neural Networks \cite{LagarisLikasFotiadis,RaissiPINNs} (PINNs) have emerged as a promising alternative to 
traditional numerical methods for solving partial differential equations. 
By embedding the governing equations directly into the training process, PINNs eliminate the need for structured meshes and naturally accommodate irregular geometries, inverse problems, parameter estimation, and data assimilation within a unified framework \cite{RaissiPINNs}. During the last few years, they have been successfully applied to a wide variety of elliptic \cite{urbanmodelling2023,stefanou2023solving}, parabolic \cite{lwight2021, Giampaolo2022GrayScottPINNs}, and hyperbolic time-dependent problems, in particular to fluid dynamics \cite{cai2021physics,liu2024discontinuity,jnini2026}.

Despite some advances, solving nonlinear hyperbolic conservation laws remains one of the major challenges for PINNs \cite{ferrer2024gradient,liu2024discontinuity,Patel2022Thermodynamically}. Unlike smooth solutions, hyperbolic systems naturally develop discontinuities in finite time, even from smooth initial conditions, leading to shock waves, contact discontinuities, and other non-smooth structures \cite{Toro2009RiemannSolvers}. 
Since PINNs approximate the solution by smooth neural networks and rely on automatic differentiation \cite{AD} to evaluate the governing equations \cite{RaissiPINNs}, the optimization problem becomes increasingly difficult after sharp structures appear. 
As a consequence, standard PINNs often exhibit slow convergence, oscillatory behavior near shocks, low accuracy, or completely fail to recover the physically relevant weak solution \cite{ferrer2024gradient,liu2024discontinuity,LLPINNs,urban2025approximate}.

A particularly appealing strategy consists of replacing the original nonlinear conservation law by an equivalent relaxation system. 
Relaxation methods were originally introduced by Jin and Xin as an efficient framework for constructing robust numerical solvers for hyperbolic conservation laws \cite{JinXin1995RelaxationSchemes}. Their central idea is to enlarge the system by introducing auxiliary variables that evolve according to a linear hyperbolic system with stiff source terms, whose equilibrium limit recovers the original conservation law. 
Beyond their mathematical elegance, relaxation systems establish a direct connection with many of the most widely used approximate Riemann solvers, including the Rusanov, Harten-Lax-van Leer-Einfeldt (HLLE), Roe and HLL-Contact (HLLC) \cite{Rusanov1961ShockWaves, HartenLaxVanLeer1983HLL, Einfeldt1988Godunov, Roe1981, ToroSpruceSpeares1994HLLC}, as shown by LeVeque and Pelanti in \cite{LEVEQUE2001572}. This close relationship suggests that the ideas behind the robustness of classical finite-volume methods may also be exploited within the PINN framework.

Recently, this idea has begun to attract attention in the PINN community \cite{zhou2024capturing,APPinns,Jnini2026CurvatureAwareOF}. In particular, Kang \emph{et al.} \cite{APPinns} introduced \emph{Asymptotic-Preserving} PINNs (APPINNs), where they demonstrated that solving the Jin--Xin relaxation system for the Euler equations instead of the original conservation laws significantly improves the accuracy and stability of neural-network approximations for shock-dominated flows \cite{APPinns}. 
The formulation uses prescribed global relaxation parameters, which may introduce excessive dissipation when characteristic speeds vary strongly across the domain.
In practice, however, these parameters depend on the unknown solution itself, while global estimates often introduce excessive numerical diffusion that unnecessarily degrades the solution away from discontinuities.

In this work, we present a general relaxation-system framework for PINNs that substantially extends previous formulations. We formulate PINNs using a broad family of relaxation systems (that can be associated with different approximate Riemann solvers) allowing the methodology to inherit the properties of well-established numerical schemes developed over several decades. To make this approach more practical, we introduce a local strategy for estimating the relaxation parameters directly from neighboring neural-network predictions, avoiding the need for global a priori bounds while preserving the linear structure of the relaxation equations. Furthermore, motivated by the observation that numerical viscosity is only required near compressive discontinuities, in the line of our previous work \cite{urban2025approximate} (see also \cite{liu2024discontinuity, LLPINNs}), we propose a shock-aware relaxation mechanism that selectively activates the relaxation process in regions of potential shock formation while recovering the original conservation laws elsewhere. 

The paper is organized as follows. Section 2 reviews hyperbolic conservation laws and the associated relaxation systems that form the foundation of our approach. Section 3 briefly introduces the PINN framework, detailing the selective relaxation strategy, the incorporation of approximate Riemann solvers, and the extension of the methodology to multiple space dimensions. Section 4 presents numerical results for a range of physics applications, including one- and two-dimensional hydrodynamics and magnetohydrodynamics (MHD) problems that demonstrate the accuracy and robustness of the proposed method. 
Finally, Section 5 summarizes the main findings and discusses possible directions for future work.

\section{Hyperbolic conservation laws}

\subsection{Mathematical definition}

A system of conservation laws in $n$ dimensions is a set of PDEs of the form
\begin{equation}\label{eq:hyp_cons_laws}
        \frac{\partial \mathbf{U}}{\partial t} + \nabla \cdot \mathbf{F}(\mathbf{U}) = 0,
\end{equation}
where $\mathbf{U}$ is a $m$-dimensional vector function of \emph{conserved} quantities, whereas $\mathbf{F}(\mathbf{U})$ represents its associated \emph{flux} matrix, whose components depend on the vector components of $\mathbf{U}$. The columns of $\mathbf{F}(\mathbf{U})$ represent then the fluxes of $\mathbf{U}$ in each coordinate direction.

In particular, a system of conservation laws in $1$D reads:
\begin{equation}\label{eq:hyp_cons_laws_1D}
        \frac{\partial \mathbf{U}}{\partial t} + \frac{\partial \mathbf{F}(\mathbf{U})}{\partial x} = 0,
\end{equation}
where now $\mathbf{F}(\mathbf{U})$ is now a vector function, called the flux vector. If this function is differentiable, we can rewrite Eq.~\eqref{eq:hyp_cons_laws_1D} as
\begin{equation}\label{eq:qslin_1D}
     \frac{\partial \mathbf{U}}{\partial t} + \mathbf{A}(\mathbf{U}) \frac{\partial \mathbf{U}}{\partial x} = 0,
\end{equation}
where $\mathbf{A}(\mathbf{U}) \in \mathbb{R}^{m \times m}$ denotes the Jacobian matrix of $\mathbf{F}(\mathbf{U})$. Throughout this work, we consider \emph{hyperbolic} systems, for which \(\mathbf{A}(\mathbf{U})\) is diagonalizable with real eigenvalues $\left \lbrace \lambda_i \right \rbrace_{i=1}^m$.

\subsection{Relaxation systems}\label{sec:relaxation_systems}

The numerical solution of nonlinear hyperbolic conservation laws relies almost exclusively on the accurate computation of fluxes across cell interfaces. 
In finite-volume methods, this task is accomplished by solving a sequence of local Riemann problems, either exactly or, more commonly, through approximate Riemann solvers. Over the last decades, a wide variety of approximate solvers have been developed, combining robustness, computational efficiency and high accuracy for problems involving strong discontinuities, frequently categorized as \emph{high-resolution shock-capturing} methods \cite{Godunov1959,Vanleer1,Vanleer2,HARTEN1987231,LIU1994200,YEE199031}. 

Among the different approaches, relaxation systems introduced by Jin and Xin in \cite{JinXin1995RelaxationSchemes}, constitute a particularly elegant framework, since they recover several classical approximate Riemann solvers from a common mathematical formulation while preserving a simple linear hyperbolic structure \cite{LEVEQUE2001572}.
The core idea is to replace the original nonlinear set of PDEs by a larger linear hyperbolic system with a stiff relaxation source term, and then to exploit the linearity of the enlarged system to construct simple and efficient numerical schemes.

Beyond their role in the construction of finite-volume methods, 
relaxation systems possess several features that make them particularly attractive within the PINN framework. 
While the original conservation laws are nonlinear and may develop discontinuous solutions, the homogeneous part of the relaxation system is linear and involves constant coefficient matrices. Consequently, the differential operators entering the PINN residual become considerably simpler, while the nonlinearities are confined to local algebraic relaxation terms. 
Moreover, the relaxation process naturally introduces a controllable amount of numerical viscosity, providing an intrinsic regularization mechanism that can improve the optimization process without modifying the underlying neural-network architecture. 
These properties suggest that relaxation systems constitute a natural bridge between the mature theory of shock-capturing methods and the younger PINNs approach.

More specifically, relaxation systems in $1$D replace the flux vector with another $m$-dimensional vector function $\mathbf{V}$ and consider the following enlarged system of PDEs, introduced by LeVeque and Pelanti in \cite{LEVEQUE2001572}:
\begin{equation}\label{eqs:relaxation_1D}
\begin{aligned}
    & \frac{\partial \mathbf{U}}{\partial t} + \frac{\partial \mathbf{V}}{\partial x} = 0, \\
    & \frac{\partial \mathbf{V}}{\partial t} - \mathbf{C} \mathbf{D} \frac{\partial \mathbf{U}}{\partial x} + \left(\mathbf{C}  + \mathbf{D} \right)\frac{\partial \mathbf{V}}{\partial x} = \frac{1}{\tau}\left(\mathbf{F}(\mathbf{U}) - \mathbf{V} \right).
\end{aligned}
\end{equation}
Here, $\tau$ is a small positive constant (which has units of time), so that the term on the right-hand side of the last equation forces $\mathbf{V}$ to approach $\mathbf{F}(\mathbf{U})$ on a time scale given by $\tau$. Moreover, $\mathbf{C}$ and $\mathbf{D}$ are two $m \times m$ matrices (to be defined in the following paragraphs) which, importantly, do not depend on the \emph{local} value of $\mathbf{U}$ in each point $(x,t)$. 
For prescribed relaxation coefficients, the homogeneous differential operator is linear in the enlarged variables, while the physical-flux nonlinearity enters through the relaxation source. In the proposed implementation, the coefficients are updated from neighbouring network predictions, so the overall training problem remains nonlinear.

Hence, Eq.~\eqref{eqs:relaxation_1D} is a \emph{linear} system of conservation laws, where the corresponding extended Jacobian matrix can be written in block form as
\begin{equation}\label{eq:jacobian_relaxation}
    \begin{bmatrix}
        0 & \mathbf{I} \\
        -\mathbf{C} \mathbf{D} & \left(\mathbf{C} + \mathbf{D} \right)
    \end{bmatrix},
\end{equation}
where $\mathbf{I}$ denotes the $m \times m$ identity matrix. As a particular example, if we set $\mathbf{D} = -\mathbf{C}$, we recover the secondary diagonal system of PDEs originally proposed by Jin and Xin.

From another perspective, the auxiliary variable $\mathbf{V}$ may be interpreted as a learned approximation to the physical flux $\mathbf{F}(\mathbf{U})$. Classical finite-volume methods construct numerical fluxes explicitly through approximate Riemann solvers, prescribing analytical formulas that depend on the neighboring states. In contrast, within the relaxation formulation the neural network predicts both $\mathbf{U}$ and $\mathbf{V}$ simultaneously, while the relaxation equations constrain $\mathbf{V}$ to converge toward the physical flux on the relaxation time scale $\tau$. The resulting flux is therefore determined implicitly during the optimization process, rather than being prescribed a priori.

A common technique to solve systems with stiff source terms is the \emph{fractional-step method} (or operator splitting) \cite{JinXin1995RelaxationSchemes,LEVEQUE2001572}: for a given timestep $t$, one first solves the non-stiff part of this system, and then updates this solution with the stiff source term to get both $\mathbf{U}$ and $\mathbf{V}$ in $t + \Delta t$. LeVeque and Pelanti \cite{LEVEQUE2001572} showed that suitable choices of the matrices $\mathbf{C}$ and $\mathbf{D}$, together with the numerical scheme described above, recover several well-known approximate Riemann solvers for~\eqref{eq:hyp_cons_laws_1D}, which are summarized below

\begin{itemize}
    \item \textbf{Rusanov}: By taking $\mathbf{D} = -\mathbf{C} = s\mathbf{I}$, where $s$ is an estimate of the maximum absolute wave speed in the solution, we recover the Rusanov approximate Riemann solver \cite{Rusanov1961ShockWaves}.

    \item \textbf{HLLE}: Instead of considering a single estimate for both the left- and right-going wave speeds, we introduce two wave speeds, $s_L$ and $s_R$, associated with the left- and right-going waves, respectively. We then set $\mathbf{C} = s_L \mathbf{I}$ and $\mathbf{D} = s_R \mathbf{I}$. This choice recovers the well-known HLLE approximate Riemann solver \cite{HartenLaxVanLeer1983HLL,Einfeldt1988Godunov}.

    \item \textbf{Roe}: By setting $\mathbf{C} = \mathbf{D} = \mathbf{\tilde{A}}$, where $\mathbf{\tilde{A}}$ is Roe's constant-coefficient Jacobian matrix \cite{Roe1981}, we recover the intermediate states of the Roe approximate Riemann solver.
    
\end{itemize}

Finally, we note that the matrices $\mathbf{C}$ and $\mathbf{D}$ should be chosen so that the relaxation system is dissipative for $\tau > 0$ to ensure numerical stability. As shown by Jin and Xin \cite{JinXin1995RelaxationSchemes}, the stability criterion is derived in this case by applying a Chapman-Enskog expansion for the function $\mathbf{V}$. At first order in $\tau$, one obtains a viscous PDE of the form
\begin{equation}\label{eq:disipative_cons_laws}
    \frac{\partial \mathbf{U}}{\partial t} + \frac{\partial \mathbf{F}(\mathbf{U})}{\partial x} = \tau\frac{\partial }{\partial x} \left(\mathbf{B}(\mathbf{U}) \frac{\partial \mathbf{U}}{\partial x} \right),
\end{equation}
with the so-called viscosity matrix
\begin{equation}\label{eq:B}
    \mathbf{B}(\mathbf{U}) = -\mathbf{A}(\mathbf{U})^2 + \left(\mathbf{C} + \mathbf{D} \right)\mathbf{A}(\mathbf{U}) - \mathbf{C} \mathbf{D},
\end{equation}
which should have non-negative eigenvalues to ensure numerical stability\cite{LEVEQUE2001572,JinXin1995RelaxationSchemes}. Hence, the matrices $\mathbf{C}$ and $\mathbf{D}$ should be chosen in such a way that the eigenvalues of $\mathbf{B}(\mathbf{U})$ are all positive. We will analyze if these matrices satisfy this condition in Sec.~\ref{sec:results}.

The role of the relaxation matrices is therefore analogous to that of the numerical viscosity in approximate Riemann solvers: they do not prescribe the flux itself, but regulate how the learned auxiliary flux approaches the physical one.
Equation \ref{eq:disipative_cons_laws} provides a direct interpretation of relaxation systems as viscosity-based regularizations of the original conservation laws. In fact, the matrix $\mathbf{B}(\mathbf{U})$ can be regarded as defining the artificial viscosity introduced by the corresponding approximate Riemann solver, whose magnitude and directional dependence are determined by the choice of the relaxation matrices. This viewpoint closely parallels the analysis of approximate Riemann solvers by Aloy, Ibáñez and Pons \cite{API1999}, who showed that many widely-used upwind methods can be interpreted as introducing different forms of numerical viscosity into the conservation laws. The relaxation formulation therefore offers a unified framework in which these viscosity operators arise naturally from the enlarged hyperbolic system, providing both a theoretical interpretation and a practical mechanism for controlling dissipation.

The flexibility of this formulation is particularly attractive for PINNs, since different relaxation systems can be embedded into the loss function with essentially the same implementation, allowing the neural network to inherit the stability and dissipation properties of a broad family of approximate Riemann solvers. The following sections develop this idea into a general PINN framework.

Finally, it is worth noting that alternative relaxation tailored to specific physical applications exist; these only relax particular variables rather than the entire flux vector. 
A celebrated example is the Suliciu relaxation system for the Euler equations \cite{suliciu1998thermodynamics}, which introduces a single auxiliary variable that relaxes only the pressure. In addition to simplifying numerical implementation, these formulations aim to reduce numerical viscosity by restricting it \emph{only} to specific waves that require viscous regularization. We will introduce the set of PDEs that define the Suliciu relaxation system and its adaptation to the PINN framework later in Sec.~\ref{sec:results}.


\section{Physics-Informed Neural Networks}

The previous section established that relaxation systems provide a unified framework encompassing a broad class of approximate Riemann solvers. In this section, we show how these systems can be embedded into Physics-Informed Neural Networks (PINNs). After a brief review of the PINN methodology, We first discuss the classical Jin-Xin formulation and identify its practical limitations for PINN training. 
We then introduce a local adaptive strategy for computing the relaxation parameters, followed by an extension to more general relaxation systems, multidimensional problems.

\subsection{General framework}

We begin this section by briefly introducing PINNs and describing how they approximate the solutions of differential equations, referring the reader for example to \cite{RaissiPINNs,cai2021physics,toscano2025pinns,urban2025unveiling,urbanmodelling2023} for more details. The main goal of PINNs is to approximate the unknown solution $\mathbf{f}(\mathbf{x})$ of a general system of PDEs
\begin{equation*}
    \mathcal{D}\left[\mathbf{f}\right](\mathbf{x}) = 0, \quad \mathbf{x} \in \Omega,
\end{equation*}
subject to the corresponding initial and boundary conditions
\begin{equation*}
    \mathcal{B}\left[\mathbf{f}\right](\mathbf{x}) = 0, \quad \mathbf{x} \in \partial \Omega,
\end{equation*}
by means of a neural network surrogate, parametrized by a set of adjustable parameters. Here, $\mathcal{D}$ denotes a (possibly nonlinear) differential operator defined over the domain $\Omega$, while $\mathcal{B}$ represents the boundary operator acting on the boundary $\partial\Omega$.

The network parameters, which we label as $\Theta$, are determined by minimizing a loss function that simultaneously enforces the governing equations together with the initial and boundary conditions. To this end, let $\left \lbrace \mathbf{x}_i \right \rbrace_{i=1}^{N_D} \subset \Omega$ and $\left \lbrace \mathbf{x}_i \right \rbrace_{i=1}^{N_B} \subset \partial \Omega$ be some \emph{training} sets of interior and boundary points, respectively. For each of these points, we calculate the derivatives of the neural network output $\mathbf{f}_\Theta$ with respect to the vector $\mathbf{x}$ to build the PDE residuals
\begin{equation*}
     \mathbf{r}_D
     (\mathbf{x};\Theta) = \mathcal{D}\left[\mathbf{f}_\Theta \right](\mathbf{x}),
\end{equation*}
and the boundary residuals
\begin{equation*}\label{eq:boundary_residuals}
     \mathbf{r}_B(\mathbf{x};\Theta) = \mathcal{B}\left[\mathbf{f}_\Theta \right](\mathbf{x}).
\end{equation*}

Once these residuals are calculated, we define respectively the PDE and the boundary losses as
 \begin{align*}
     &\mathcal{L}_D(\Theta) = \frac{1}{N_D}\sum_{i=1}^{N_D}{\lVert \mathbf{r}_{D}(\mathbf{x}_i;\Theta)\rVert^2}, \quad \mathbf{x}_i \in \Omega,  \\
     &\mathcal{L}_B(\Theta) = \frac{1}{N_B}\sum_{i=1}^{N_B}{\lVert \mathbf{r}_{B}(\mathbf{x}_i;\Theta)\rVert^2}, \quad \mathbf{x}_i \in \partial\Omega, 
 \end{align*}
where $\lVert \cdot \rVert$ denotes the $L_2$ norm. Combining these two losses, the final loss function that a PINN seeks to minimize is given by
\begin{equation}\label{eq:pinn_loss}
     \mathcal{L}(\Theta) = \mathcal{L}_D(\Theta) + \omega_B\mathcal{L}_B(\Theta),
\end{equation}
where $\omega_B>0$ is a weighting coefficient that balances the relative importance of the PDE and boundary losses during the minimization of the loss~\eqref{eq:pinn_loss}.

Minimizing the loss function~\eqref{eq:pinn_loss} therefore constitutes an optimization problem, requiring the use of a suitable optimization algorithm. While first-order gradient-based methods, such as Adam \cite{adam} and stochastic gradient descent (SGD) \cite{robbins1951stochastic}, remain the standard choice in many deep learning applications, second-order optimizers based on Newton's method have become increasingly popular in the context of PINNs. These methods have been shown to substantially improve convergence and accuracy while requiring significantly fewer trainable parameters \cite{urban2025unveiling,kiyani2025optimizer,Jnini2026CurvatureAwareOF}. Accordingly, in this work we employ the \emph{SSBroyden} optimizer, originally proposed by Al-Baali and Khalfan in \cite{Al-Baali2005}, which has demonstrated excellent performance across a wide range of PINN applications \cite{urban2025unveiling,kiyani2025optimizer}.

\subsection{Relaxation systems with PINNs}\label{sec:relaxation_systems_options}

Although the previous section showed that relaxation systems provide a general framework encompassing a broad family of approximate Riemann solvers, their application within Physics-Informed Neural Networks has so far remained very limited. 
Existing works have focused almost exclusively on the classical Jin-Xin relaxation system, demonstrating that replacing the original conservation laws by their relaxation counterpart can substantially improve the approximation of shock-dominated flows. 
We therefore use this formulation as the starting point to introduce the methodology proposed in this work, before extending it to more general relaxation systems.

Recently, PINNs combined with relaxation methods have been proposed to solve the Euler equations by Kang \emph{et al.} in \citep{APPinns}. In that work, they considered PINNs to obtain the solution for this case by minimizing the residuals of the corresponding Jin-Xin relaxation system, defined as
\begin{equation}\label{eq:rD_1D}
    \mathbf{r}_D(\mathbf{x};\Theta) =
    \begin{bmatrix}
        \partial_t \mathbf{U}_\Theta + \partial _x \mathbf{V}_\Theta  \\
         \tau \left(\partial_t \mathbf{V}_\Theta +\mathbf{M}\partial_x \mathbf{U}_\Theta + \mathbf{N} \partial_x\mathbf{V}_\Theta \right) + \mathbf{S}_\Theta
    \end{bmatrix},
\end{equation}
where 
\begin{align*}
    \mathbf{M} &= -\mathbf{C} \mathbf{D}, \\
    \mathbf{N} &= \mathbf{C} +  \mathbf{D}, \\
    \mathbf{S}_\Theta &= \mathbf{V}_\Theta - \mathbf{F}(\mathbf{U}_\Theta),
\end{align*}
and
\begin{equation*}
\mathbf{D}
= -\mathbf{C} = 
\mathrm{diag}(d_1,d_2,\ldots,d_m),
\end{equation*}
being
\begin{equation}\label{eq:dj_Kang}
d_j
=
\sup_{(x,t) \in \Omega}
|\lambda_j(x,t)|.
\end{equation}
In this section, we present substantial modifications of the proposed approach of Kang \emph{et al.} that aim to improve and make this approach more practical. Algorithm~\ref{alg:relax-PINNs} outlines the resulting methodology considered in this work, which is explained in detail in the following paragraphs.

The proposed methodology consists of two complementary modifications. 
First, we introduce a selective relaxation strategy that activates numerical viscosity only in regions where it is required to stabilize the solution. Second, we replace the globally prescribed relaxation parameters by locally adaptive estimates computed directly from neighboring neural-network predictions, closely following the philosophy of approximate Riemann solvers used in finite-volume methods. Together, these modifications considerably improve both the flexibility and the practical applicability of relaxation-based PINNs.

\subsubsection{Selective relaxation strategy}

The first key ingredient of the proposed algorithm is motivated by the
observation that, although relaxation systems with $\tau>0$ introduce
numerical viscosity throughout the computational domain
(see Eq.~\eqref{eq:disipative_cons_laws}), previous studies indicate that
PINNs can accurately approximate hyperbolic conservation laws by modifying
the PDE residuals only in regions of potential shock formation
\cite{urban2025approximate,liu2024discontinuity,LLPINNs}.
We therefore seek to retain a nonzero relaxation time only in compressive
regions, while enforcing the equilibrium limit
$\mathbf{V}=\mathbf{F}(\mathbf{U})$ elsewhere, which formally corresponds
to $\tau=0$.

Instead of prescribing a constant relaxation time throughout the domain,
as in \cite{APPinns}, we introduce the modulated parameter
\begin{equation}\label{eq:taustar}
    \tau^*=\tau(1-\lambda),
\end{equation}
where
\begin{equation}\label{eq:lambda_shock}
    \lambda=
    \frac{1}{
    \alpha\left(
    \left|\frac{\partial u_x}{\partial x}\right|
    -\frac{\partial u_x}{\partial x}
    \right)+1},
\end{equation}
is the shock-annihilating factor introduced in
\cite{liu2024discontinuity}, with $\alpha>0$ and $u_x$ the fluid velocity.
Thus, $\lambda\simeq0$ in strongly compressive regions, where
$\tau^*\simeq\tau$, whereas $\lambda\simeq1$ elsewhere, where
$\tau^*\simeq0$. This localizes the relaxation-induced viscosity near
potential shocks while largely suppressing unnecessary diffusion in smooth
regions and across linearly degenerate waves. As shown below, this
substantially improves the resolution of contact discontinuities without
compromising shock stability.

A further practical issue arises when $\tau^*\rightarrow0$. 
Although the relaxation system should enforce the equilibrium condition $\mathbf{V}=\mathbf{F}(\mathbf{U})$, its convergence during optimization depends on the relative magnitude of the residual $\mathbf{S}_\Theta=\mathbf{V}_\Theta-\mathbf{F}(\mathbf{U}_\Theta)$ compared with the remaining PDE residuals. 
If this contribution is too small, convergence towards equilibrium may become unnecessarily slow. Therefore,
we rescale the second component of the relaxation residual as follows
\begin{equation}\label{eq:rD_1D_final}
    \mathbf{r}_D(\mathbf{x};\Theta) =
    \begin{bmatrix}
        \partial_t \mathbf{U}_\Theta
        + \partial_x \mathbf{V}_\Theta \\[2mm]
        \dfrac{
        \tau^*
        \left(
        \partial_t \mathbf{V}_\Theta +\mathbf{M}\partial_x \mathbf{U}_\Theta + \mathbf{N} \partial_x\mathbf{V}_\Theta
        \right)
        + \mathbf{S}_\Theta
        }
        {(1-\lambda)+\varepsilon\lambda}
    \end{bmatrix},
\end{equation}
with $\varepsilon\in(0,1]$. In non-compressive regions,
$\lambda = 1$, so that the contribution of
$\mathbf{S}_\Theta$ is
amplified by a factor \(1/\varepsilon\), corresponding to an enhancement by \(1/\varepsilon^2\) in its squared contribution to the loss. 
In contrast, in shock regions
$\lambda\rightarrow 0$, the denominator approaches unity, and the original relaxation residual is recovered. Equation~\eqref{eq:rD_1D_final}
defines the PDE residuals used in the applications shown hereafter
(see Algorithm~\ref{alg:relax-PINNs}).

\subsubsection{Approximate Riemann solvers within the PINN framework}

The final aspect that we address concerns the choice of the matrices $\mathbf{C}$ and $\mathbf{D}$. In the reference implementation provided by Kang \emph{et al.} \footnote{\url{https://github.com/kkminger/APNN/blob/main/1-D/sod_omega_v/sod_omegav_net.py}}, the $d_j$ parameters defined in Eq.~\eqref{eq:dj_Kang} are prescribed \emph{a priori} rather than determined during training. Consequently, this approach has limited practical applicability, since the characteristic speeds are generally not known in advance and depend on the solution itself.  

A straightforward alternative would be to estimate these parameters from the maximum characteristic speed obtained by evaluating the neural network over the entire training set. However, such a global strategy presents two important drawbacks. First, it requires evaluating the network over a sufficiently dense set of collocation points, making the procedure increasingly expensive as the dimensionality of the problem grows. Second, the resulting global wave-speed estimate generally overestimates the local characteristic speeds throughout most of the computational domain, introducing unnecessary numerical viscosity and reducing the accuracy of the solution away from discontinuities.

In this work, we propose estimating the relaxation parameters using a strategy analogous to that employed for computing wave-speed estimates in approximate Riemann solvers. Rather than relying on global quantities, these parameters are computed \emph{locally} from neighboring predictions of the neural network. 
Unlike finite-volume methods, where the left and right states are naturally provided by neighboring computational cells, PINNs represent the solution as a continuous function over the entire computational domain. This makes it possible to construct the neighboring states required by approximate Riemann solvers simply by evaluating the neural network at nearby locations. In this way, classical wave-speed estimation techniques can be incorporated almost unchanged into the PINN framework, replacing neighboring cell averages (or reconstructed variables near the interfaces) by neighboring neural-network predictions.

Specifically, for each point $(x,t)$, the network is evaluated at the neighboring points
$(x-\Delta x,t)$ and $(x+\Delta x,t)$, thereby defining the corresponding left ($L$) and right ($R$) states around that point.
With this approach, the relaxation parameters remain independent of the local value of $\mathbf{U}(x,t)$, so that the homogeneous part of the relaxation system preserves its linear structure. At the same time, the numerical viscosity becomes locally adaptive, as it is determined from
the neighboring states at $(x \pm \Delta x,t)$. 

Next, from these left and right states, we compute the corresponding relaxation parameters associated with the approximate Riemann solvers introduced in the previous section. For instance, in the Rusanov relaxation system, we evaluate the smallest ($\lambda_1$) and largest ($\lambda_m$) eigenvalues at both states and define the wave-speed estimate as
\begin{equation}\label{eq:rusanov}
    s = \max \left\{
        |\lambda_{1_L}|,\,
        |\lambda_{1_R}|,\,
        |\lambda_{m_L}|,\,
        |\lambda_{m_R}|
    \right\},
\end{equation}
after which we simply set $\mathbf{D}=-\mathbf{C}=s\mathbf{I}$.

In the same way, for the HLLE relaxation system we can compute the wave-speed estimates $s_L$ and $s_R$ using different formulas proposed in the literature. In this work, we consider the simple choice introduced by Davis in \cite{DavisHLLE}, which can be written in terms of the computed left and right states as
\begin{equation}\label{eq:davis}
    s_L = \min \left(\lambda_{1_L},\lambda_{1_R} \right), \quad s_R = \max \left(\lambda_{m_L},\lambda_{m_R} \right),
\end{equation}
and we compare it also with the choices introduced by Einfeldt in \cite{Einfeldt1988Godunov} 
\begin{equation}\label{eq:einfeldt}
    s_L = \min \left(\lambda_{1_L}, \tilde{\lambda}_1 \right), \quad s_R = \max \left(\tilde{\lambda}_m, \lambda_{m_R} \right),
\end{equation}
where $\tilde{\lambda}_1$ and $\tilde{\lambda}_m$ are the minimum and macimum eigenvalues of the corresponding Roe Jacobian matrix. After the calculation of these parameters with any of these two choices, we set $\mathbf{C} = s_L \mathbf{I}$ and $\mathbf{D} = s_R \mathbf{I}$. 

Finally, we will also explore the choice $\mathbf{C} = \mathbf{D} = \mathbf{\tilde{A}}$, where $\mathbf{\tilde{A}}$ is some Roe-type Jacobian matrix linearization which again depends on the left and right states. For example, for the Euler equations, we will consider the Jacobian linearization proposed by Roe in \cite{Roe1981}, or the matrix proposed by \cite{pelanti2020roe} to reproduce the HLLC \cite{ToroSpruceSpeares1994HLLC} solver.

\begin{figure}[t!]
\begin{algorithm}[H]
\caption{Relaxation approach for 1D flows
}
\label{alg:relax-PINNs}
\begin{algorithmic}[1]
  \State \textbf{Input:} $\Omega$, $\partial \Omega$, $\tau$, $\Delta x$, $\alpha$, $\varepsilon$, $\eta$.
  \State \textbf{Output:} PINN solution: $\left(\mathbf{U}_\Theta,\mathbf{V}_{\Theta} \right)$.
  \State Initialize trainable variables $\Theta$
  \While{$\mathcal{J}(\Theta) > \eta$}
  \State Calculate $\partial_x u_x \equiv \frac{\partial u_x}{\partial x}$ for each point $\mathbf{x} \in \Omega$.
  \State Calculate $\lambda$ with Eq.~\eqref{eq:lambda_shock} using $\alpha$ to obtain $\tau^*$, given by Eq.~\eqref{eq:taustar}.
  \State Compute $\mathbf{x}_{L} = (x-\Delta x,t)$ and $\mathbf{x}_{R} = (x+\Delta x,t)$.
  \State Obtain left and right states by evaluating the neural network at $\mathbf{x}_L$ and $\mathbf{x}_R$, respectively.  
  \State Calculate the relaxation system parameters to assemble the matrices $\mathbf{C}$ and $\mathbf{D}$.
  \State Obtain the mean-squared error of the vector residuals~\eqref{eq:rD_1D_final} to calculate the PDE loss.
  \State Calculate the mean-squared error of the initial/boundary residuals, for the points $(x,t)$ belonging to $\partial \Omega$.
  \State Obtain the total loss function~\eqref{eq:pinn_loss} and perform an optimization step.
  \EndWhile
\end{algorithmic}
\end{algorithm}
\end{figure}

The resulting methodology substantially generalizes previous relaxation-based PINN formulations. 
Besides introducing locally adaptive relaxation parameters evaluated during training, it naturally accommodates a broad family of relaxation systems associated with different approximate Riemann solvers. 
Consequently, the same implementation can exploit the robustness and shock-capturing properties of well-established finite-volume schemes while preserving the mesh-free character and flexibility of Physics-Informed Neural Networks. The following subsection extends these ideas to multidimensional systems of conservation laws.

\subsection{Multidimensional problems}\label{sec:multidimensional}

Relaxation systems for $n$-dimensional systems of conservation laws, as stated by Jin and Xin in \cite{JinXin1995RelaxationSchemes}, introduce 
$n$ auxiliary $m$-component flux vectors
that relax to the vector fluxes in each coordinate direction. 
For each of these auxiliary functions, we consider the same relaxation differential equations as in the one-dimensional formulation, independently along the corresponding spatial direction. 

For example, for two-dimensional flows, we introduce two vector functions, $\mathbf{V}$ and $\mathbf{W}$, which evolve together with the vector of conserved variables $\mathbf{U}$ according to the following set of PDEs:
\begin{equation}\label{eqs:relaxation_2D}
\begin{aligned}
    & \frac{\partial \mathbf{U}}{\partial t} + \frac{\partial \mathbf{V}}{\partial x} + \frac{\partial \mathbf{W}}{\partial y} = 0, \\
    & \frac{\partial \mathbf{V}}{\partial t} - \mathbf{C}_x \mathbf{D}_x \frac{\partial \mathbf{U}}{\partial x} + \left(\mathbf{C}_x  + \mathbf{D}_x \right)\frac{\partial \mathbf{V}}{\partial x} = \frac{1}{\tau}\left(\mathbf{F}_x(\mathbf{U}) - \mathbf{V} \right), \\
    & \frac{\partial \mathbf{W}}{\partial t} - \mathbf{C}_y \mathbf{D}_y \frac{\partial \mathbf{U}}{\partial y} + \left(\mathbf{C}_y  + \mathbf{D}_y \right)\frac{\partial \mathbf{W}}{\partial y} = \frac{1}{\tau}\left(\mathbf{F}_y(\mathbf{U}) - \mathbf{W} \right),
    \end{aligned}
\end{equation}
where $\mathbf{F}_x(\mathbf{U})$ and $\mathbf{F}_y(\mathbf{U})$ are the vector fluxes in the $x-$ and $y-$directions, respectively. The matrices $\mathbf{C}_x$ and $\mathbf{D}_x$ are associated with the wave speeds in the $x$-direction, whereas $\mathbf{C}_y$ and $\mathbf{D}_y$ are the corresponding matrices for the wave speeds in the $y$-direction.

Unlike the one-dimensional case, multidimensional problems require defining the direction along which the neighboring states are constructed. Since numerical viscosity should primarily act across discontinuities rather than tangentially to them, we choose this direction based on the local pressure ($p$) gradient, which provides a robust estimate of the shock normal in compressible flows. We therefore define the unit vector
\begin{equation}\label{eq:normal_shock}
    \mathbf{n} \equiv \begin{bmatrix}
        n_x \\
        n_y
    \end{bmatrix}
    = \frac{\nabla p}{\lVert \nabla p \rVert},
\end{equation}
and then we define the neighbor by evaluating the neural network at $(t,x\pm n_x \Delta x, y \pm n_y \Delta y)$, where $\Delta x$ and $\Delta y$ are small predefined constants. This vector has been used in many studies to define the normal direction of a shock wave in hydrodynamics \cite{Lovely1999, 10.1093/mnras/stw487, WU2013501}. Once these states have been calculated, we compute the matrices $\mathbf{C}_x$ and $\mathbf{D}_x$ from the Jacobian of $\mathbf{F}_x$ using the same procedure as in the one-dimensional case. Analogously, the matrices $\mathbf{C}_y$ and $\mathbf{D}_y$ are obtained from the Jacobian of $\mathbf{F}_y$. 


As in the one-dimensional case, we introduce numerical viscosity only in regions of potential shock formation. 
In multiple dimensions, we
identify such regions through the divergence of the velocity field
$\mathbf{u}=(u_x,u_y)^T$,
\begin{equation}\label{eq:divu}
    \nabla\cdot\mathbf{u}
    =
    \frac{\partial u_x}{\partial x}
    +
    \frac{\partial u_y}{\partial y}.
\end{equation}
The shock-annihilating factor is then generalized as
\begin{equation}\label{eq:lambda_shock_2D}
    \lambda
    =
    \frac{1}{
    \alpha\left(
    \left|\nabla\cdot\mathbf{u}\right|
    -
    \nabla\cdot\mathbf{u}
    \right)+1},
\end{equation}
so that $\lambda\simeq0$ in strongly compressive regions and
$\lambda\simeq1$ elsewhere. The modified relaxation time is again
defined by Eq.~\eqref{eq:taustar}.

Following the one-dimensional formulation, the relaxation residuals
are rescaled to enforce more strongly the equilibrium
conditions
$\mathbf{V}_\Theta=\mathbf{F}_x(\mathbf{U}_\Theta)$ and
$\mathbf{W}_\Theta=\mathbf{F}_y(\mathbf{U}_\Theta)$ as
$\tau^*\rightarrow0$. 
The resulting vector residuals are
\begin{equation}\label{eq:rD_2D_final}
    \mathbf{r}_D(\mathbf{x};\Theta) =
    \begin{bmatrix}
        \partial_t \mathbf{U}_\Theta
        + \partial_x \mathbf{V}_\Theta
        + \partial_y \mathbf{W}_\Theta
        \\[2mm]
        \dfrac{
        \tau^*
        \left(
        \partial_t \mathbf{V}_\Theta +\mathbf{M}_x\partial_x \mathbf{U}_\Theta + \mathbf{N}_x \partial_x\mathbf{V}_\Theta
        \right)
        + \mathbf{S}^{(x)}_\Theta
        }
        {(1-\lambda)+\varepsilon\lambda}
        \\[4mm]
        \dfrac{
        \tau^*
        \left(
        \partial_t \mathbf{W}_\Theta
        +\mathbf{M}_y\partial_y \mathbf{U}_\Theta + \mathbf{N}_y \partial_y\mathbf{W}_\Theta
        \right)
        + \mathbf{S}^{(y)}_\Theta
        }
        {(1-\lambda)+\varepsilon\lambda}
    \end{bmatrix},
\end{equation}
where
\begin{align*}
    \mathbf{M}_i &= - \mathbf{C}_i \mathbf{D}_i, \quad i=x,y \\
    \mathbf{N}_i &=  \mathbf{C}_i + \mathbf{D}_i, \quad i=x,y, \\
    \mathbf{S}_\Theta^{(x)} &= \mathbf{V}_\Theta - \mathbf{F}_x(\mathbf{U}_\Theta), \\
    \mathbf{S}_\Theta^{(y)} &= \mathbf{W}_\Theta - \mathbf{F}_y(\mathbf{U}_\Theta).
\end{align*}

Algorithm~\ref{alg:relax-PINNs_2D} summarizes the resulting 2D procedure.

\begin{figure}[t!]
\begin{algorithm}[H]
\caption{Relaxation approach for 2D flows}\label{alg:relax-PINNs_2D}
\begin{algorithmic}[1]
  \State \textbf{Input:} $\Omega$, $\partial \Omega$, $\tau$, $\Delta x$, $\Delta y$, $\alpha$, $\varepsilon$, $\eta$.
  \State \textbf{Output:} PINN solution: $\left(\mathbf{U}_\Theta,\mathbf{V}_{\Theta}, \mathbf{W}_\Theta \right)$.
  \State Initialize trainable variables $\Theta$
  \While{$\mathcal{J}(\Theta) > \eta$}
  \State Calculate $\frac{\partial u_x}{\partial x}$ and $\frac{\partial u_y}{\partial y}$ for each point $\mathbf{x} \in \Omega$ to get the divergence~\eqref{eq:divu}
  \State Calculate $\lambda$ with Eq.~\eqref{eq:lambda_shock_2D} using $\alpha$ to obtain $\tau^*$, given in Eq.~\eqref{eq:taustar}.
  \State Obtain the direction vector~\eqref{eq:normal_shock} from the calculation of $\frac{\partial p}{\partial x}$ and $\frac{\partial p}{\partial y}$.
  \State Compute $\mathbf{x}_{L} = (x-n_x\Delta x,y-n_y\Delta y,t)$ and $\mathbf{x}_{R} = (x+n_x\Delta x,y+n_y\Delta y,t)$.
  \State Obtain left and right states by evaluating the neural network at $\mathbf{x}_L$ and $\mathbf{x}_R$, respectively.  
  \State Calculate $\mathbf{C}_x$ and $\mathbf{D}_x$ using the corresponding formulas with these states from the Jacobian of $\mathbf{F}_x$, and the matrices $\mathbf{C}_y$ and $\mathbf{D}_y$ from the Jacobian of $\mathbf{F}_y$.
  \State Obtain the mean-squared error of the vector residuals~\eqref{eq:rD_2D_final} to calculate the PDE loss.
  \State Calculate the mean-squared error of the initial/boundary residuals, for the points $(x,t)$ belonging to $\partial \Omega$.
  \State Obtain the total loss function~\eqref{eq:pinn_loss} and perform an optimization step.
  \EndWhile
\end{algorithmic}
\end{algorithm}
\end{figure}

\section{Results}\label{sec:results}

In this section, we assess the performance and generality of the proposed relaxation-system approach to PINNs through a sequence of numerical experiments of increasing complexity. We first consider the classical Sod and Lax shock-tube problems as representative one-dimensional benchmarks in hydrodynamics, using them to examine the main ingredients of the methodology introduced in Sec. III.
Our assessment includes the relaxation formulation, the selective activation of numerical viscosity, and the local determination of the relaxation parameters. 
These tests also provide a basis for comparing different relaxation systems associated with approximate Riemann solvers before applying the resulting methodology to more complex systems, including relativistic hydrodynamics, magnetohydrodynamics, and multidimensional flows. The objective is therefore to assess and calibrate the numerical ingredients in simple one-dimensional problems and subsequently test the resulting framework in increasingly general settings.

\subsection{1D Euler equations}

We first consider the one-dimensional Euler equations as a representative hyperbolic system, using the Sod and Lax shock-tube problems to assess the ability of the proposed relaxation-based PINN framework to resolve shocks, contact discontinuities, and rarefaction waves. These are:
\begin{equation}\label{eq:euler}
     \mathbf{U} =
     \begin{pmatrix}
     \rho \\
     \rho u_x \\
     \mathcal{E}
     \end{pmatrix},
     \quad 
     \mathbf{F\left(\mathbf{U} \right)}=
     \begin{pmatrix}
         \rho u_x \\
         \rho u_x^2 + p \\
         u_x\left(\mathcal{E} + p \right)
     \end{pmatrix}.
\end{equation}
Here, $\rho$ represents the density of the fluid, $u_x$ is the fluid velocity, $p$ is the pressure, and $\mathcal{E}$ is the total energy density, which is defined as
\begin{equation}
     \mathcal{E} = \frac{\rho u_x^2}{2} + \rho e,
 \end{equation}
being $e$ the specific internal energy. 

The pressure $p$ is provided by an equation of state (EoS) $p=p(\rho,e)$ that closes the system. In this and all of the following cases, we consider an ideal gas, so that
\begin{equation}\label{eq:ideal_gas}
     p = (\gamma-1)\rho e,
 \end{equation}
where $\gamma > 1$ is the adiabatic index. 
We note that the Euler equations can also be written in the form given in Eq.~\eqref{eq:qslin_1D}. We refer the reader, for example, to \cite{Toro2009RiemannSolvers} to see the Jacobian matrix for this case together with its associated set of eigenvalues and eigenvectors.

\subsubsection{Numerical setup}

For each case studied here, we employed a fully-connected neural network architecture with $6$ hidden layers and $30$ neurons each. We considered the $\tanh$ as the activation function in every hidden layer. The training sets of points are randomly generated in the $x-t$ solution domain, following a uniform distribution and periodically changed every $250$ training iterations. Each of these sets contains $15000$ points, and the training process spans $20000$ iterations in total. We choose the final time small enough, so that the fastest wave does not reach the chosen spatial domain boundaries. Hence, our boundary data only consists on the initial condition for each problem in a collection of points $\left \lbrace x_i, t_i = 0 \right \rbrace_{i=1}^{N_b}$, where we set $N_b=1000$, which are also periodically changed every $250$ iterations. The values for the parameters $\tau$, $\Delta x$, $\varepsilon$ and $\alpha$ in Algorithm~\ref{alg:relax-PINNs} are provided in the next subsections. The interested reader can find all these hyperparameters summarized in Appendix~\ref{app:hyperparameters}.

\subsubsection{Calibration on Sod and Lax shock tubes}

We first use the Sod and Lax shock-tube problems as calibration tests to assess the main numerical ingredients of the methodology proposed in this work, summarized in Algorithm~\ref{alg:relax-PINNs},
and to establish a baseline set of parameters for the subsequent experiments.

We consider the Sod shock tube problem, defined by the initial conditions:
\begin{equation*}
    \begin{bmatrix}
        \rho \\
        u_x \\
        p
    \end{bmatrix}_L
    =
    \begin{bmatrix}
        1 \\
        0 \\
        1
    \end{bmatrix},
    \quad
    \begin{bmatrix}
        \rho \\
        u_x \\
        p
    \end{bmatrix}_R
    =
    \begin{bmatrix}
        0.125 \\
        0 \\
        0.1
    \end{bmatrix},
\end{equation*}
and an ideal EoS with $\gamma = 1.4$. The computational domain for this problem is $\left(x,t\right) \in \left[-2.5,2.5 \right] \times \left[0,1 \right]$, with the initial discontinuity located at $x=0$.  

As a second calibration problem, we use the Lax shock tube problem, whose initial conditions are given by
\begin{equation*}
    \begin{bmatrix}
        \rho \\
        u_x \\
        p
    \end{bmatrix}_L
    =
    \begin{bmatrix}
        0.445 \\
        0.698 \\
        3.528
    \end{bmatrix},
    \quad
    \begin{bmatrix}
        \rho \\
        u_x \\
        p
    \end{bmatrix}_R
    =
    \begin{bmatrix}
        0.5 \\
        0 \\
        0.571
    \end{bmatrix},
\end{equation*}
again with $\gamma = 1.4$. The computational domain for this problem is $\left(x,t\right) \in \left[-2.5,2.5 \right] \times \left[0,0.8 \right]$, with the initial discontinuity located at $x=0$.

\paragraph*{Diagnostics.}
To quantify the accuracy of the different formulations, we compare the PINN solution with a high-resolution reference solution using discrete $L_1$ and $L_2$ error norms. For a generic variable $q$, evaluated at the same set of spatial points, we define
\begin{eqnarray}
L_1(q)=\frac{1}{N}\sum_{i=1}^{N}
\left|q_i-q_i^{\mathrm{ref}}\right|,
\qquad
\nonumber \\
L_2(q)=
\left[
\frac{1}{N}\sum_{i=1}^{N}
\left(q_i-q_i^{\mathrm{ref}}\right)^2
\right]^{1/2},
\end{eqnarray}
where $N$ is the number of points used for the comparison. 

Global error norms do not, however, distinguish between errors associated with the displacement of a discontinuity and those caused by its numerical smearing. We therefore complement them with a measure of the effective thickness of shocks and contact discontinuities. For a transition between two asymptotic states $q_L$ and $q_R$, we define the $10$--$90\%$ thickness as
\begin{equation}
\delta_q \equiv \left|x_{90}-x_{10}\right|,
\label{def_delta}
\end{equation}
where $x_{10}$ and $x_{90}$ are the positions at which the numerical solution reaches
\begin{equation}
q_{10}=q_L+0.1(q_R-q_L),
\qquad
q_{90}=q_L+0.9(q_R-q_L),
\end{equation}
respectively. This provides a simple measure of the numerical diffusion associated with each discontinuity and allows solutions obtained with different relaxation parameters or formulations to be compared.
The transition locations are determined by evaluating the trained network on a locally refined interval around each discontinuity. The resulting widths are checked for convergence independently of the sampling used in the figures and global error norms.

For the Sod shock tube, or any later test where both shock and contact discontinuity are present, we report separately the thickness of both discontinuities, denoted by $\delta_{\mathrm{sh}}$ and $\delta_{\mathrm{c}}$, respectively, computed from the density profile using the definition (\ref{def_delta}). 
The distinction is particularly relevant for assessing the selective relaxation strategy: the numerical methodology should provide sufficient dissipation to stabilize the shock while avoiding unnecessary diffusion of the contact discontinuity. We therefore use the combination of global error norms and discontinuity thicknesses to assess both the overall accuracy and the local shock-capturing properties of the different formulations.
These diagnostics provide complementary information: a sharper discontinuity does not necessarily imply a more accurate solution, since insufficient regularization may reduce the measured transition width while simultaneously increasing the global error.

\begin{figure}[t!]
    \centering
    \includegraphics[width=\columnwidth]{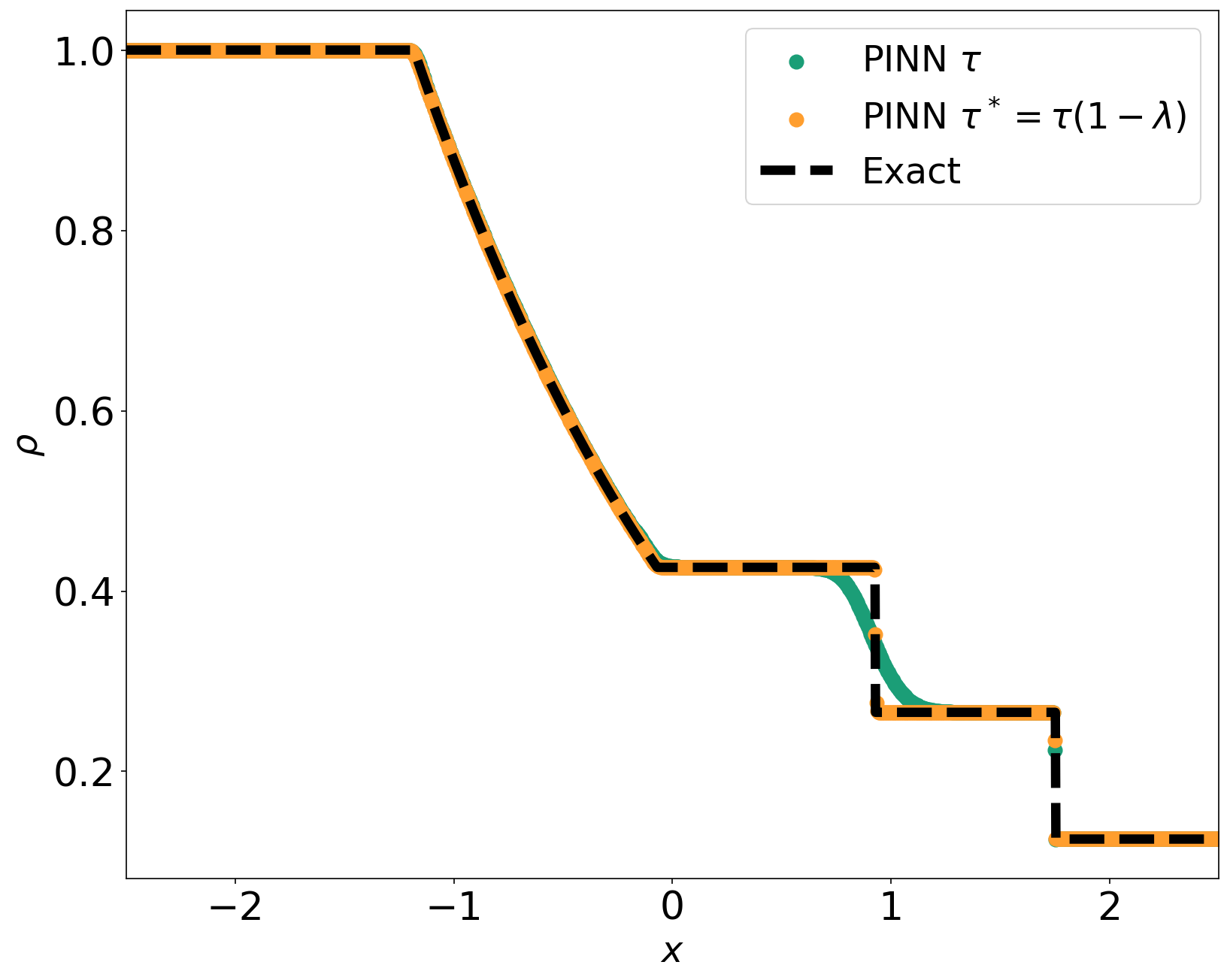}
\caption{Density profiles for the Sod shock-tube problem at time $t=1$ obtained with the HLLE relaxation system using a constant relaxation time ($\tau$) and the selective relaxation strategy ($\tau^*$), compared with the exact solution. Both formulations capture the shock and rarefaction wave with similar accuracy, while the selective relaxation almost completely removes the numerical smearing of the contact discontinuity by suppressing artificial viscosity outside compressive regions. For both cases, we set $\tau = 0.005$ and $\Delta x = 0.01$. To calculate $\tau^*$ we set $\alpha =0.01$ in Eq.~\eqref{eq:lambda_shock}.}\label{fig:density_sod_comparing_taus}
\end{figure}

\begin{table}[t!]
    \centering
    \begin{tabular}{cccccc}
         Problem & $\tau$ / $\tau^*$ & \makecell{$L_1(\rho,u_x,p)$ \\ $\times 10^{-3}$}  & \makecell{$L_2(\rho,u_x,p)$ \\ $\times 10^{-2}$} & $\delta_{\mathrm{c}}$ & $\delta_{\mathrm{sh}}$  \\
         \hline
         \multirow{2}{*}{Sod} & $\tau$&  $\left(6.7, 2.8, 1.1 \right) $ & $\left(1.7, 3.1, 0.7 \right)$ & $0.28$ & $0.0026$ \\
         & $\tau^*$&  $\left(0.5, 1.5, 0.5 \right)$ & $\left(0.5, 3.1, 0.7 \right)$ & $0.0068$ & $0.0021$ \\ \hline
         \multirow{2}{*}{Lax} & $\tau$&  $\left(61,10,13 \right) $ & $\left(13,7,9 \right) $ & $0.48$ & $0.0042$ \\
         & $\tau^*$& $\left(2.8,5.9,7.0 \right) $ & $\left(4.3,8.2,9.8 \right) $ & $0.0024$ & $0.0037$ \\ \hline
    \end{tabular}
    \caption{Comparison between the error metrics corresponding to the PINN predictions for the Sod and the Lax tube problems with constant ($\tau$) and selective ($\tau^*$) relaxation. Values of $\tau$, $\Delta x$ and $\alpha$ (the latter only used to compute $\tau^*$) are provided in the caption of Fig.~\ref{fig:density_sod_comparing_taus}.}
    \label{tab:errors_constant_vs_selective}
\end{table}

\begin{table*}[t!]    \begin{tabular}{ccccccc}
         Problem & $\tau$ & $\Delta x$ & \makecell{$L_1(\rho,u_x,p)$ \\ $\times 10^{-2}$} & \makecell{$L_2(\rho,u_x,p)$ \\ $\times 10^{-2}$}& \makecell{$\delta_{\mathrm{c}}$ \\ $\times 10^{-3}$} & \makecell{$\delta_{\mathrm{sh}}$ \\ $\times 10^{-4}$}  \\ \hline \hline
         \multirow{8}{*}{Sod} & $0.1$ & $0.01$ & $(0.05,0.14,0.05) $ & $(0.6,2.6,0.6) $ & $ 10$ & $54$ \\
         & $0.01$ & $0.01$ & $(0.04,0.10,0.03)$ & $(0.5,2.2,0.4) $ & $5$ & $50$ \\
         & $0.005$ & $0.01$ & $(0.05,0.12,0.05)$ & $(0.6,2.5,0.5) $ & $6.8$ & $21$ \\
         & $0.001$ & $0.01$ & $(1.8, 3.3, 1.0) $ & $(3, 14, 3) $ & $1.8$ & $3.2$ \\ 
         & $0.005$ & $0.02$ & $(0.13,0.16,0.10) $ & $(0.9,0.8,0.3)$ & $5.4$ & $50$ \\ 
         & $0.005$ & $0.01$ & $(0.05,0.12,0.05) $ & $(0.6,2.5,0.5)$ & $6.8$ & $21$ \\
         & $0.005$ & $0.005$ & $(0.3,0.6,0.2) $ & $(1,7,1) $ & $1.6$ & $1.2$ \\ 
         & $0.005$ & $0.001$& $(3.8,3.7,1.4) $ & $(8,11,3) $ & -- & $1.2$ \\ 
         & variable & $\mathbf{0.01}$ & $\mathbf{(0.03,0.03,0.02) }$ & $\mathbf{(0.18,0.06,0.06)} $ & $\mathbf{3.6}$ & $\mathbf{1.2}$ \\ \hline 
         \multirow{8}{*}{Lax} & $0.1$ & $0.01$ &  $(0.49,0.26,0.37) $ & $(6.2,2.5,3.7) $ &  $6.5$ & $72$ \\
         & $0.01$ & $0.01$ & $(0.23,0.43,0.50)$ & $(3.9,6.5,7.7) $ & $2.1$ & $66$ \\
         & $0.005$ & $0.01$ & $(0.14,0.30,0.35) $ & $(3.0,5.8,7.0) $ & $2.4$ & $37$ \\
         & $0.001$ & $0.01$ & $(15,6,7) $ & $(37,17,21)$ & -- & $1.0$ \\
         & $0.005$ & $0.02$ & $(0.15,0.28,0.33) $ & $(3.1,5.4,6.5) $ & $1.2$ & $37$ \\
         & $0.005$ & $0.01$ & $(0.14,0.30,0.35) $ & $(3.0,5.8,7.0) $ & $2.4$ & $37$ \\
         & $0.005$ & $0.005$ & $(12,4,5) $ & $(32,20,23) $ & $0.2$ & -- \\
         & $0.005$ & $0.001$ & $(11,20,25)$ & $(24,25,34) $ & $0.3$ & $1$ \\
         & variable & $\mathbf{0.01}$ & $\mathbf{(0.09,0.12,0.15) }$ & $\mathbf{(2.8,3.4,4.2) }$ & $\mathbf{1.0}$ & $\mathbf{1.2}$ \\
    \end{tabular}
    \caption{Study of the role of the hyperparameters $\tau$ and $\Delta x$ for the Sod and the Lax tube problems. For every test we adopted our proposed selective relaxation strategy, where $\alpha = 0.01$ in Eq.~\eqref{eq:lambda_shock} and $\varepsilon = 1$. The dashes in $\delta_{c}$ and $\delta_{sh}$ indicate that the PINN prediction does not reproduce correctly the contact or the shock waves, respectively. The last rows for each problem correspond to the curriculum strategy described in the text to reduce $\tau$ with the iterations.}
    \label{tab:errors_varying_parameters}
\end{table*}

\paragraph{The role of selective relaxation time.}
We begin by comparing the predictions obtained using a constant relaxation time $\tau$ with those obtained using the modulated relaxation time $\tau^*$ according to Eq.~\eqref{eq:taustar}. For this test, we consider the HLLE relaxation system corresponding to the Einfeldt wave-speed estimates given by Eq.~\eqref{eq:einfeldt}, with $\Delta x = 0.01$ and $\tau = 0.005$. $\tau^*$ is obtained by setting $\alpha = 0.01$ in Eq.~\eqref{eq:lambda_shock}.
Figure~\ref{fig:density_sod_comparing_taus} illustrates the PINN density predictions for the Sod shock-tube problem obtained with both strategies. These experiments are carried out with $\varepsilon = 1$ in~\eqref{eq:rD_1D_final} to study only the effect of the chosen relaxation time. Later, we will also explore the effect of varying $\varepsilon$ on the predicted solution.

Selective relaxation primarily improves the resolution of the contact discontinuity, as shown in Table~\ref{tab:errors_constant_vs_selective}. 
Its density-based thickness decreases by factors of approximately 40 and 200 in the Sod and Lax problems, respectively, whereas the shock thickness changes comparatively little. The density $L_1$ error decreases by more than an order of magnitude in both tests, and the density $L_2$ error decreases by approximately a factor of three. Improvements in velocity and pressure are less uniform: their $L_1$ errors decrease, whereas the corresponding $L_2$ errors remain unchanged or increase slightly. These results support the intended localization of relaxation-induced diffusion: the main effect of selective relaxation is not simply to reduce the overall amount of numerical viscosity, but to localize it in compressive regions where regularization is required, while largely suppressing it across linearly degenerate waves and smooth regions.

\paragraph{Sensitivity to $\tau$ and $\Delta x$ and numerical viscosity}

We also investigate the role of the hyperparameters $\tau$ and $\Delta x$
in the optimization process and the overall performance of the PINN.
As shown in Table~\ref{tab:errors_varying_parameters}, both parameters
control the effective numerical dissipation introduced by the relaxation
system.

The dependence on $\Delta x$ can be understood by examining the
eigenvalues of the Chapman--Enskog viscosity matrix~\eqref{eq:B}.
For the HLLE relaxation system, these are
\begin{equation}\label{eq:mui}
    \mu_i =
    \left(\lambda_i-s_L\right)
    \left(s_R-\lambda_i\right),
\end{equation}
where $\lambda_i$ are the eigenvalues of the Jacobian
$\mathbf{A}(\mathbf{U})$. As $\Delta x\rightarrow0$, the neighboring
states used to estimate $s_L$ and $s_R$ approach the local state, and
the wave-speed estimates approach the smallest and largest local
characteristic speeds, respectively. Consequently, the viscosity
associated with the extremal characteristic fields decreases, with
$\mu_1,\mu_m\rightarrow0$, although the intermediate eigenvalues do not generally vanish.

Table ~\ref{tab:errors_varying_parameters} shows that sharper discontinuities do not necessarily correspond to more accurate solutions. Excessively small values of $\tau$ or $\Delta x$ can reduce the transition width while substantially increasing the global error or preventing recovery of the correct wave pattern. 
To reduce the numerical viscosity while maintaining a stable training process, we propose a \emph{curriculum} strategy, in which the viscosity is gradually reduced throughout the optimization process. The network is first trained with a relatively large amount of viscosity to obtain a stable approximation, and then the viscosity is progressively decreased to improve the resolution of the discontinuities. Specifically, training starts with a sufficiently large relaxation time $\tau_0$,  which is subsequently multiplied by a factor $r < 1$ every time we change the training points ($250$ iterations). To assess the effectiveness of the proposed curriculum strategy, the last rows of Table~\ref{tab:errors_varying_parameters} for each problem show the error metrics obtained for the Sod and the Lax problems using the proposed curriculum strategy. For both cases, we set $\tau_0 = 0.01$ and $r=0.94$. If $\tau$  is reduced too rapidly or reaches excessively small values,
the training process becomes unstable, and the PINN prediction does not recover the correct physical solution.

\paragraph{The role of the parameter $\varepsilon$.} 
Finally, we investigate the role of the parameter $\varepsilon$, which controls the relative weight of the equilibrium residual
$\mathbf{S}_\Theta=\mathbf{V}_\Theta-\mathbf{F}(\mathbf{U}_\Theta)$
outside compressive regions.
For a fixed relaxation time and a positive denominator, the rescaling in Eq. (\ref{eq:rD_1D_final}) leaves the zero-residual equations unchanged. It modifies the relative weighting of the equations during optimization and therefore the accuracy with which equilibrium is enforced at finite training error.

Since this residual is amplified by a factor $1/\varepsilon$ 
when $\lambda\rightarrow1$, excessively small values of $\varepsilon$ at the beginning of training strongly unbalance the different contributions to the loss and may hinder convergence.
We therefore adopt a curriculum strategy in which $\varepsilon$ is
progressively reduced during training, simultaneously with the periodic renewal of the collocation points. Table~\ref{tab:errors_wk} compares
the results obtained with $\varepsilon=1$, for which no additional
rescaling is introduced, with those obtained using this progressive
decrease of $\varepsilon$.

The effect is most clearly seen in the resolution of the discontinuities. For both the Sod and Lax problems, reducing $\varepsilon$ leads to smaller values of both $\delta_{\rm c}$ and $\delta_{\rm sh}$. 
The improvement in the global error norms is more problem dependent: it is noticeable for the Sod test, whereas for the Lax problem the $L_1$ and $L_2$ errors remain essentially unchanged.

\begin{table}[h!]
    \centering
    \begin{tabular}{cccccc}
         Problem & $\varepsilon$ & \makecell{$L_1(\rho,u_x,p)$ \\ $\times 10^{-2}$}  & \makecell{$L_2(\rho,u_x,p)$ \\ $\times 10^{-2}$} & \makecell{$\delta_{\mathrm{c}}$ \\ $\times 10^{-3}$} & \makecell{$\delta_{\mathrm{sh}}$ \\ $\times 10^{-4}$}  \\
         \hline
         \multirow{2}{*}{Sod} & $1$ & $(0.03,0.03,0.02)$ & $\left(0.18, 0.08, 0.08 \right)$ & $3.14$ & $1.24$ \\
         & variable &  $\left(0.01, 0.03, 0.02 \right)$ & $\left(0.05, 0.06, 0.06 \right)$ & $1.72$ & $0.80$ \\ \hline
         \multirow{2}{*}{Lax} & $1$ &  $(0.09,0.12,0.15) $ & $(2.8,3.4,4.2)$ & $1.04$ & $1.20$ \\
         & variable & $\left(0.12,0.11,0.14 \right) $ & $(3.0,3.4,4.2) $ & $0.64$ & $0.80$ \\ \hline
    \end{tabular}
    \caption{Error metrics for the Sod and Lax shock-tube problems obtained with $\varepsilon=1$ and with a variable $\varepsilon$ following the curriculum strategy described in the text. In the latter case, $\varepsilon$ decreases linearly from $0.7$ to $0.001$, updating each time the collocation points are renewed. All other
    hyperparameters are the same as those used for the curriculum results reported in the last rows of Table~\ref{tab:errors_varying_parameters}.}
    \label{tab:errors_wk}
\end{table}

As a partial summary of this calibration study, 
the Sod and Lax tests lead to several consistent conclusions. Selective relaxation substantially reduces the artificial diffusion introduced at contact discontinuities while preserving the regularization required at shocks.
The parameters $\tau$ and $\Delta x$ control the effective dissipation, with excessively small values reducing the robustness of the optimization. 
In addition, the parameter $\varepsilon$ controls the
relative enforcement of the equilibrium condition
$\mathbf{V}=\mathbf{F}(\mathbf{U})$ outside compressive regions, with very small values at the beginning of training leading to a strong imbalance between the different contributions to the loss.

These observations motivate the use of a double curriculum strategy. The training is initialized with comparatively large values of both $\tau$ and $\varepsilon$, providing sufficient regularization and a less strongly imbalanced loss. 
As training proceeds, $\tau$ is
progressively reduced to decrease the relaxation-induced numerical
viscosity, while $\varepsilon$ is simultaneously decreased to enforce more strongly the equilibrium condition away from shocks and further reduce residual artificial diffusion. 
We therefore adopt selective relaxation together with this double curriculum strategy in the solver comparison below and in all subsequent tests, unless explicitly stated otherwise. The choice of reference relaxation system is addressed next.

\subsubsection{Comparison of approximate Riemann solvers}\label{sec:riemann_solvers}

Having established the main properties of the proposed relaxation-based PINN framework using the Sod and Lax shock-tube problems, we now investigate the role of the underlying relaxation system and, in particular, its connection to different approximate Riemann solvers. 
The aim is to assess whether the proposed methodology can accommodate different choices of numerical viscosity while preserving the accuracy and robustness observed in the previous tests. We consider the relaxation systems presented in Section~\ref{sec:relaxation_systems_options}, associated with the Rusanov, HLLE, Roe, HLLC, and Suliciu solvers, using the same one-dimensional test problems and numerical setup to provide a consistent comparison. For every relaxation system, we fix $\Delta x = 0.01$ and use the modulated relaxation time defined in Eq.~\eqref{eq:taustar}, with $\alpha=0.01$ in Eq.~\eqref{eq:lambda_shock}. For all cases, we also consider the double curriculum strategy defined in the previous subsection, with $\tau_0 = 0.01$ and $r=0.94$ and $\varepsilon$ decreasing linearly from $0.7$ to $0.001$.

\begin{figure*}[t!]
    \centering
    \includegraphics[width=0.8\textwidth]{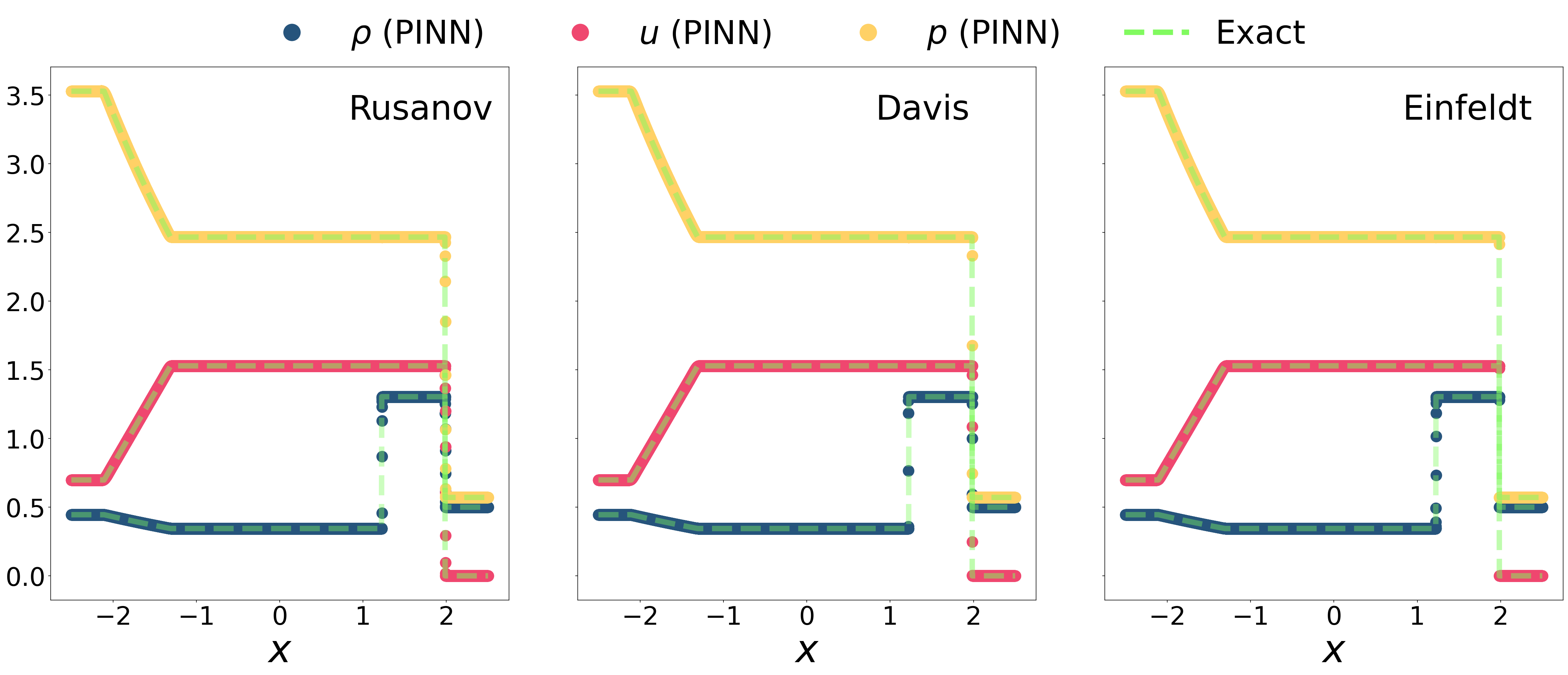}
    \caption{PINN predictions for the Lax shock tube problem considering the Rusanov and HLLE relaxation systems, the latter with Davis and Einfeldt wave-speed estimates. The network is evaluated at $5000$ uniformly spaced points in the $x$-direction.}
    \label{fig:solution_lax_hll}
\end{figure*}

\begin{table}[h!]
    \centering
    \begin{tabular}{cccc}
         Problem & Wave-speeds & $\delta_{\mathrm{sh}}$  & $\left(\mu_1,\mu_2,\mu_3 \right)$  \\ \hline \hline
         \multirow{3}{*}{Sod} & Rusanov & $1.0 \times 10^{-3}$ & $\left(4.41,4.48,1.74 \right)$ \\
         & HLLE (Davis) & $7.0 \times 10^{-4}$ & $\left(1.23,2.64,1.23 \right)$ \\ 
         & HLLE (Einfeldt) & $8.0 \times 10^{-5}$ & $\left(0.19,1.50,-0.04 \right)$ \\ \hline
         \multirow{3}{*}{Lax} & Rusanov & $8.0 \times 10^{-4}$ & $\left(9.65,9.05,3.93 \right)$ \\
         & HLLE (Davis) & $3.2 \times 10^{-4}$ & $\left(2.68,4.88,2.57 \right)$ \\ 
         & HLLE (Einfeldt) & $8.0 \times 10^{-5}$ & $\left(0.63,2.49,-0.37 \right)$ \\ \hline
    \end{tabular}
    \caption{Shock thickness $\delta_{\mathrm{sh}}$ and eigenvalues
    $\mu_i$ of the Chapman-Enskog viscosity matrix~\eqref{eq:B} for
    different wave-speed estimates in the Sod and Lax problems.
    The eigenvalues are evaluated at a representative point within the
    shock, defined as the midpoint between $x_{10}$ and $x_{90}$.
    The neighboring states used to estimate $s_L$ and $s_R$ are obtained
    with $\Delta x=0.01$, consistently with the value used in the
    corresponding PINN calculations.}
    \label{tab:delta_sh_hlle}
\end{table}

Figure~\ref{fig:solution_lax_hll} shows the PINN predictions for the
Lax shock-tube problem obtained with the Rusanov and HLLE relaxation
systems. For the latter, we consider both the Davis
(Eq.~\eqref{eq:davis}) and Einfeldt (Eq.~\eqref{eq:einfeldt})
wave-speed estimates. The same set of hyperparameters is used in all
cases to provide a consistent comparison. All three choices accurately
reproduce the global solution, although the amount of numerical
smearing across the shock depends significantly on the wave-speed
estimate. 
The Einfeldt estimates give the narrowest shocks in these tests, reducing the measured thickness by factors of 10-12.5 relative to Rusanov and 4-8.75 relative to Davis
(Table~\ref{tab:delta_sh_hlle}). 
A similar behavior is observed for the Sod problem.

To relate these differences to the numerical viscosity introduced by the relaxation system, we evaluate the eigenvalues of the
Chapman-Enskog viscosity matrix~\eqref{eq:B}, given by Eq.~\eqref{eq:mui}. 
The values reported in
Table~\ref{tab:delta_sh_hlle} are evaluated at a representative point within the shock using the same value $\Delta x=0.01$ employed during training. 
A clear association is observed between the reduction of the
Chapman--Enskog viscosity eigenvalues and the sharpening of the shock profile. This is consistent with the interpretation of
$\mathbf{B}$ as the leading-order diffusive correction introduced by the relaxation system. This relation should not, however, be
interpreted as a direct proportionality between the values of
$\mu_i$ and the measured shock thickness, since the latter also
depends on the finite-$\tau$ relaxation dynamics and on the PINN
optimization.

An important qualification concerns the sign of these eigenvalues.
For the HLLE relaxation system,
$\mu_i=(\lambda_i-s_L)(s_R-\lambda_i)$, so that
$\mu_i\geq0$ whenever the estimated wave speeds bracket all
characteristic speeds, $s_L\leq\lambda_i\leq s_R$. 
This corresponds to the usual subcharacteristic condition and ensures a dissipative Chapman-Enskog correction.
Instead, a negative value of $\mu_i$ formally corresponds to anti-diffusion in the associated characteristic field and signals a local violation of this condition.
As shown in Table~\ref{tab:delta_sh_hlle}, the Rusanov and Davis estimates satisfy this condition at the representative shock states,
whereas the Einfeldt estimate yields a slightly negative eigenvalue for both tests.

The negative eigenvalues show that the local subcharacteristic condition is not satisfied everywhere by these wave-speed estimates. Nevertheless, the trained networks recover accurate profiles in the experiments reported here. This is an empirical observation about the resulting approximations and optimization procedure; it does not establish stability or convergence of the relaxation model outside the subcharacteristic regime.
The matrix $\mathbf{B}$ arises from the Chapman-Enskog expansion and
characterizes the leading-order dissipative properties of the
relaxation system in the small-$\tau$ limit, whereas the PINN solves the full relaxation equations at finite $\tau$. 
Moreover, the optimization process, the finite representation capacity of the network, and the sampling of the residuals also affect the practical behavior of the method. Consequently, a local violation of this condition does not necessarily imply failure of the trained PINN. Indeed, despite the small negative eigenvalues reported in Table~\ref{tab:delta_sh_hlle}, the Einfeldt approach consistently provides accurate and particularly sharp solutions in the tests considered here.

With only minor modifications of the implementation, the framework
can also accommodate relaxation systems based on approximate Riemann solvers with additional characteristic structure, such as HLLC or Roe (see Sec.~II\,B). 
In conventional finite-volume hydrodynamics, these
solvers generally provide a more accurate representation of the
intermediate characteristic fields, and particularly of contact
discontinuities, than two-wave solvers such as HLLE. 
In the present framework, however, this advantage is less evident. Selective relaxation already suppresses most of the artificial viscosity away from compressive regions, substantially reducing the diffusion of the
contact discontinuity observed with a standard HLLE formulation.
The relevant question is therefore whether the additional
characteristic structure of HLLC or Roe provides a significant
advantage once selective relaxation is applied.
Moreover, as shown by LeVeque and Pelanti in \cite{LEVEQUE2001572}, three-wave systems may also be unstable due to the presence of negative eigenvalues in the Chapman-Enskog viscosity matrix. 
In addition, for the choice $\mathbf{C}=\mathbf{D}= \mathbf{\tilde{A}}$, the homogeneous relaxation matrix in Eq. (\ref{eq:jacobian_relaxation}) is defective and lacks a complete eigenvector basis, so the corresponding enlarged system is only weakly hyperbolic \cite{LEVEQUE2001572}.

\begin{figure*}[t!]
    \centering
    \begin{tabular}{cc}
        \includegraphics[width=.4\textwidth]{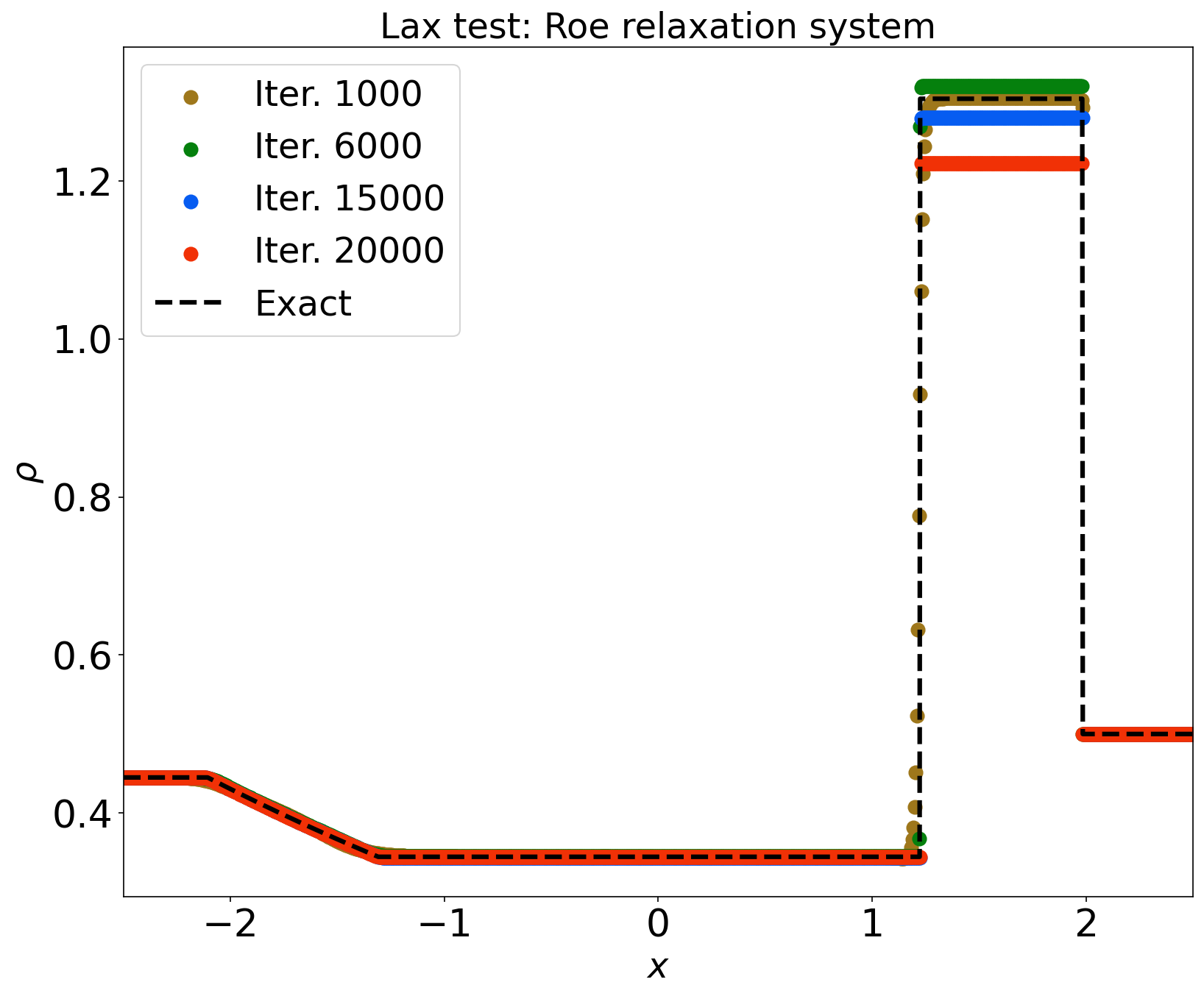} &  
        \includegraphics[width=.4\textwidth]{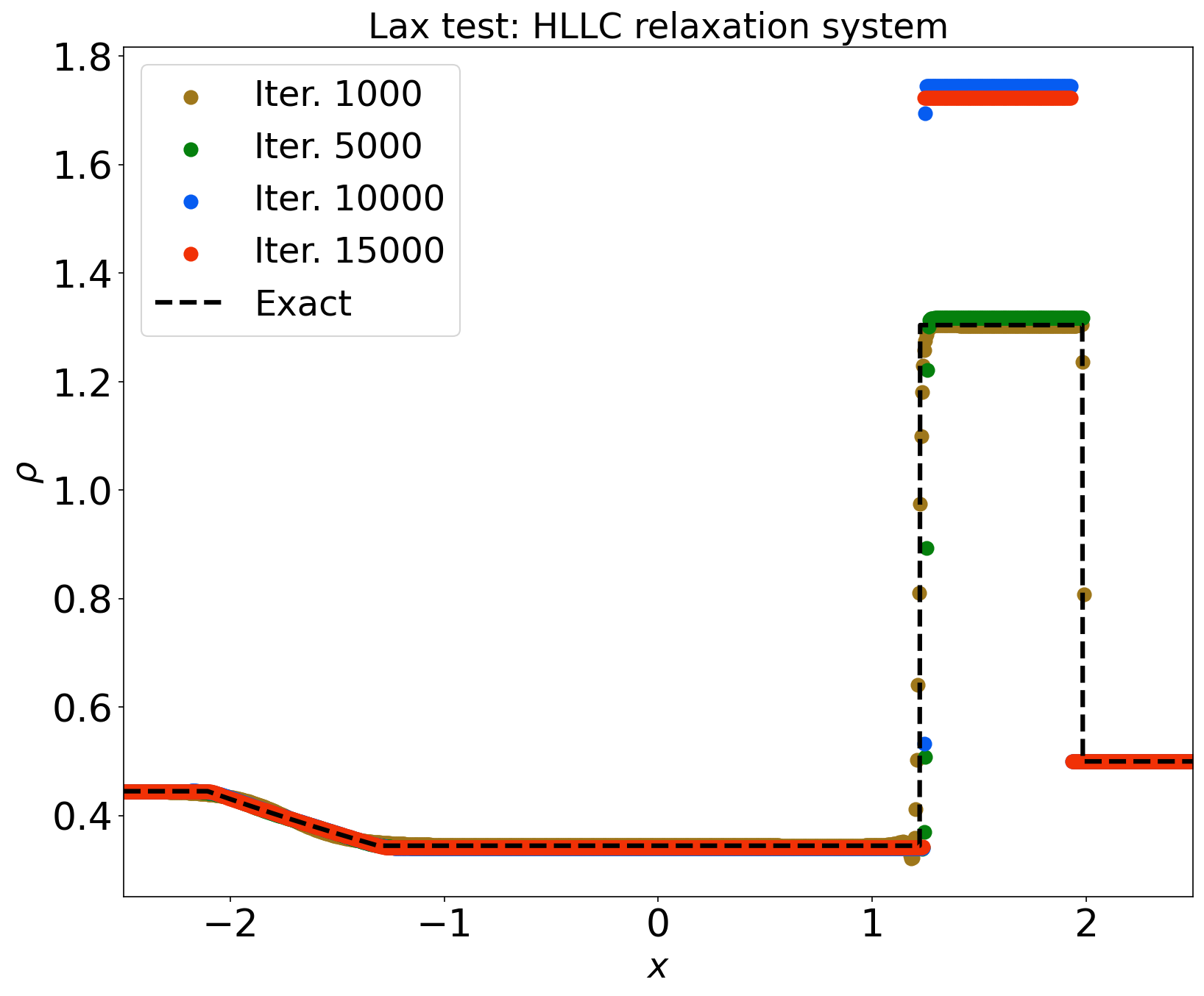} 
    \end{tabular}
    \caption{Density predictions of the Lax tube test corresponding to the Roe (left) and HLLC relaxation systems at different training iterations. }
    \label{fig:roe_lax}
\end{figure*}

Fig.~\eqref{fig:roe_lax} shows the corresponding density predictions at different training iterations for the Lax tube problem. For the Roe- and HLLC-related formulations tested here, the density plateau between the contact and shock remains sensitive to the training iteration and does not stabilize within the reported optimization budget. Similar behaviour was observed with the additional relaxation-time choices considered. We therefore do not use these formulations in the subsequent applications. These observations concern the particular relaxation models and training procedures tested here.

The last set of equations we will consider in this section corresponds to the Suliciu relaxation system \cite{suliciu1998thermodynamics}. The Euler equations are modified by introducing an auxiliary variable $\pi$ that relaxes to the pressure again on a time scale given by $\tau$, leading to the following hyperbolic system of conservation laws~\eqref{eq:hyp_cons_laws_1D}
\begin{equation}
     \mathbf{U} =
     \begin{pmatrix}
     \rho \\
     \rho u_x \\
     \mathcal{E}
     \end{pmatrix},
     \quad 
     \mathbf{F\left(\mathbf{U} \right)}=
     \begin{pmatrix}
         \rho u_x \\
         \rho u_x^2 + \pi \\
         u_x\left(\mathcal{E} + \pi \right)
     \end{pmatrix},
\end{equation}
together with an equation for the evolution of the auxiliary variable $\pi$, which is given by
\begin{equation}
    \tau^* \left(\frac{\partial \pi}{\partial t}+ u_x \frac{\partial \pi}{\partial x} + \frac{c^2}{\rho}\frac{\partial u_x}{\partial x} \right)= p - \pi 
\end{equation}
with $c$ being a parameter with units of linear momentum density, and $\tau^*$ being related with $\tau$ given by Eq.\eqref{eq:taustar}. Its residual is rescaled analogously to Eq. (\ref{eq:rD_1D_final}).

A Chapman-Enskog expansion of these equations reveals that the original Euler equations, with now $\mathbf{U}$ and $\mathbf{F}(\mathbf{U})$ given in~\eqref{eq:euler}, are modified following Eq.~\eqref{eq:disipative_cons_laws}, where now the viscosity matrix is given by
\begin{equation}
    \mathbf{B}(\mathbf{U}) 
    = 
    \frac{\eta}{\rho}
    \begin{bmatrix}
        0 & 0 & 0 \\
        -u_x  & 1 & 0 \\
        -u_x^2 & u_x  & 0
    \end{bmatrix},
\end{equation}
being
\begin{equation}
    \eta = \frac{c^2}{\rho} - \rho a^2,
\end{equation}
and
\begin{equation}
    a = \sqrt{\frac{\gamma p}{\rho}},
\end{equation}
the sound speed. To avoid negative eigenvalues, we should choose $c$ so that
\begin{equation}\label{eq:stability_suliciu}
    c \geq \rho a,
\end{equation}
ensuring numerical stability as $\tau \to 0$. Here, we consider the simple estimate
\begin{eqnarray}\label{eq:c_suliciu}
    c = \max \left(\rho_L a_L, \rho_R a_R \right).
\end{eqnarray}

\begin{table}[h!]
    \centering
    \begin{tabular}{cccccc}
         Problem & System & \makecell{$L_1(\rho,u_x,p)$ \\ $\times 10^{-2}$}  & \makecell{$L_2(\rho,u_x,p)$ \\ $\times 10^{-2}$} & \makecell{$\delta_{\mathrm{c}}$ \\ $\times 10^{-3}$} & \makecell{$\delta_{\mathrm{sh}}$ \\ $\times 10^{-4}$}  \\
         \hline
         \multirow{2}{*}{Sod} & HLLE & $(0.03,0.03,0.02)$ & $\left(0.18, 0.08, 0.08 \right)$ & $1.72$ & $0.80$ \\
         &  Suliciu & $(0.03,0.04,0.03)$ & $(0.31,0.08,0.07)$ & $0.99$ & $2.96$ \\ \hline
         \multirow{2}{*}{Lax} & HLLE & $(0.20,0.19,0.24)$ & $(4.0,4.8,6.0)$ & $0.64$ & $0.80$ \\
         &  Suliciu &  $(0.18,0.17,0.23)$ & $(3.9,4.4,5.8)$ & $0.14$ & $3.60$ \\ \hline
    \end{tabular}
    \caption{Comparison between the error metrics corresponding to the PINN predictions for the Sod and the Lax tube problems obtained with the HLLE (Einfeldt) relaxation system in conjunction with the Einfeldt wave-speeds and the Suliciu relaxation system.}
    \label{tab:hlle_vs_suliciu}
\end{table}

The Suliciu relaxation system introduces, up to first order in $\tau$, \emph{only} a bulk viscosity. Therefore, it does not act on contact discontinuities, but only on shocks or rarefactions (where there is compression or expansion of the fluid). In fact, it can be readily seen that solving this system using the fractional-step method described in Sec.~\ref{sec:relaxation_systems} yields the waves of HLLC \cite{ToroSpruceSpeares1994HLLC}, with speeds $s_L = u_L - c/\rho_L$ and $s_R = u_R + c/\rho_R$ \cite{Bouchut2004NonlinearStability}.

Table~\ref{tab:hlle_vs_suliciu} shows that 
the Suliciu formulation produces narrower contacts in both tests, whereas HLLE (with Einfeldt wave-speed estimates) gives narrower shocks. The global-error comparison is problem dependent: Suliciu improves the Sod $L_1$ errors in the reported runs, while HLLE performs better for Lax. However, the former improves the representation of the contact discontinuities for both Sod and Lax tubes, as we can notice by comparing the values of $\delta_c$ obtained with both relaxation systems. Since the Suliciu relaxation system only modifies the pressure in the flux vector $\mathbf{F}(\mathbf{U})$, the equilibrium condition outside the compressive regions becomes more restricted, allowing the neural network to capture other intricate structures with greater precision. This difference will become even more visible when we consider $2$D problems in Sec.~\ref{sec:2D}.

In summary, the results of this section indicate that, within the present relaxation-PINN framework, the additional characteristic structure of the Roe and HLLC formulations does not translate into improved robustness or accuracy. On the other hand, the Suliciu relaxation system yields an implementation even more simple than HLLE, with only one extra auxiliary variable, and a better representation of contact discontinuities. However, HLLE offers a more general formulation that can be readily extended to other hyperbolic systems, whereas the Suliciu idea of relaxing \emph{only} the pressure cannot be directly extended to other problems (for example in ideal MHD, as noticed later by Bouchut et al.\cite{Bouchut2007}). We adopt the HLLE relaxation system as our reference formulation for the remainder of this work, where we assess its applicability to more complex systems of equations rather than repeat the solver comparison for each physical problem.

\subsection{Relativistic hydrodynamics}

\begin{figure*}[t!]
    \centering
    \includegraphics[width=.9\textwidth]{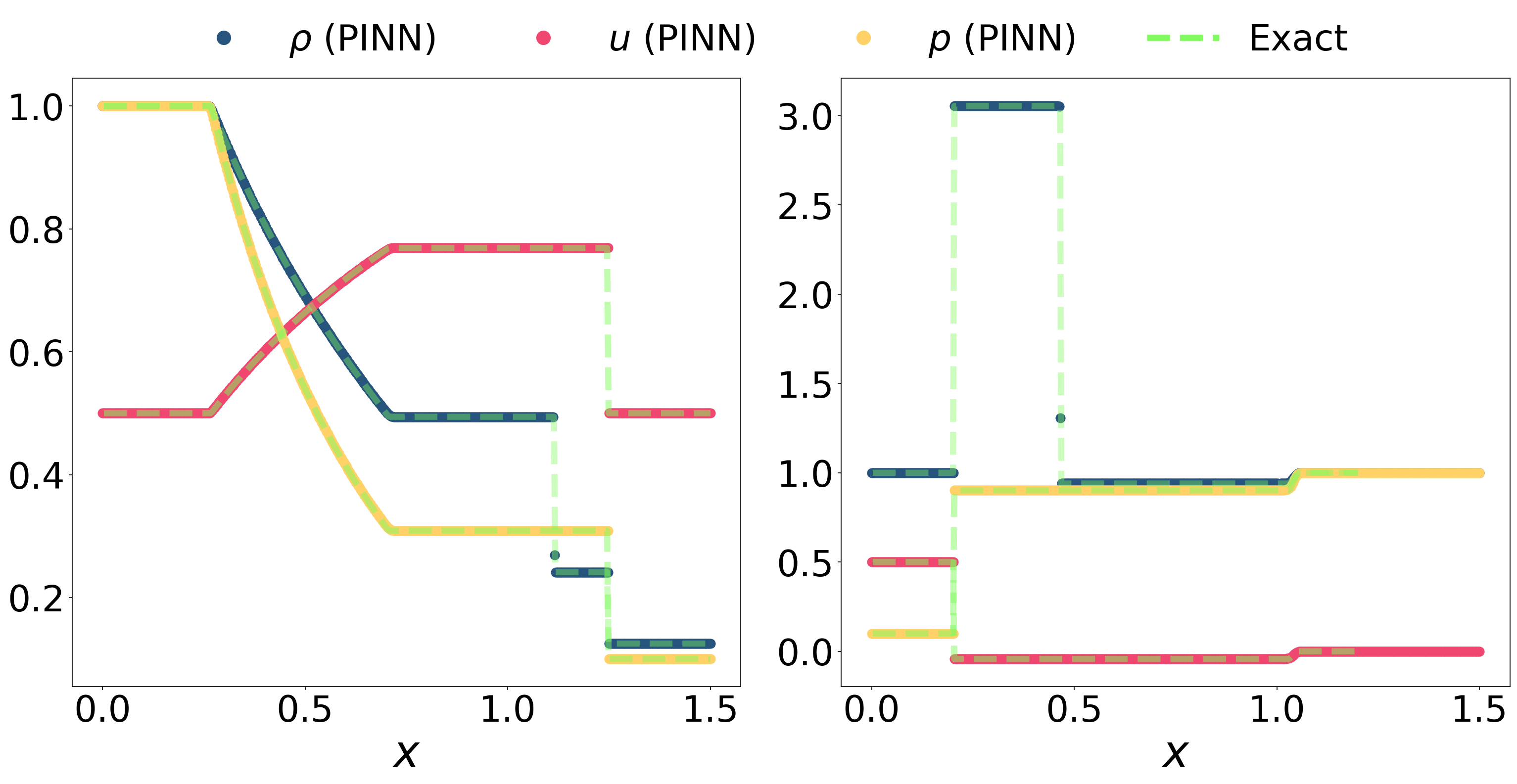}
    \caption{PINN predictions obtained for problem 1 (left) and problem 2 (right) with the HLLE relaxation system. The wave-speeds have been obtained using the Einfeldt velocity estimates, where the Roe eigenvalues are given by Eulderink and Mellema in~\cite{EulderinkMellema}. The plot shows $500$ uniformly spaced points in the $x$-direction evaluated by the trained network at $t=0.8$. Exact solutions are obtained using the \emph{Riemann} script of Martí and Muller\cite{Marti1999}.}
    \label{fig:rel_hlle}
\end{figure*}

Relativistic hydrodynamics provides a first test of whether the framework extends without substantial modification to systems in which the relation between primitive and conserved variables is nonlinear and primitive recovery is nontrivial. 
Despite this additional complexity, the equations
retain the same hyperbolic conservation-law structure considered in Sec.~IV\,A. 
Neglecting viscosity and thermal conductivity, their one-dimensional form, in units where the speed of light $c=1$, is given by
\begin{equation}
     \mathbf{U} =
     \begin{pmatrix}
     \rho W\\
     \rho h W^2u \\
     \rho h W^2 - p
     \end{pmatrix},
     \quad 
     \mathbf{F\left(\mathbf{U} \right)}=
     \begin{pmatrix}
         \rho Wu \\
         \rho h W^2 u^2 + p  \\
          \rho h W^2u
     \end{pmatrix},
 \end{equation}
where $W = \left(1-u^2 \right)^{-1/2}$ is the Lorentz factor and $h = 1 + e + p/\rho$ is the total specific enthalpy.
The corresponding Jacobian matrix is likewise diagonalizable with real eigenvalues, and the system therefore remains hyperbolic.
 
The Lorentz factor and the specific enthalpy introduce a nonlinear
relation between the primitive and conserved variables that is
considerably more involved than in the non-relativistic case. 
In conservative numerical schemes, the flux vector $\mathbf{F}$ cannot in general be expressed explicitly in terms of $\mathbf{U}$, requiring the primitive variables $\mathbf{q}=(\rho,u,p)^T$ to be recovered by solving the nonlinear system $\mathbf{U}=\mathbf{U}(\mathbf{q})$ before the fluxes can be evaluated.

This complication is naturally avoided in the PINN formulation, since the network outputs can be chosen to be the primitive variables themselves. 
Extending the framework from the Euler equations to
relativistic hydrodynamics then only requires redefining 
$\mathbf{U}$ and $\mathbf{F}$ in terms of these variables, together with the corresponding relaxation coefficients. Following the calibration of Sec.~IV\,A, we use the HLLE relaxation system with the Einfeldt
wave-speed estimates throughout this section. The PINN predictions
are compared with exact Riemann solutions obtained using the
\emph{Riemann} script of Martí and Müller~\cite{Marti1999}.

The problems we consider here in this section correspond to the first two problems suggested by Ferrer-Sánchez \emph{et al.} in~\cite{ferrer2024gradient}. For the first one (\textit{problem 1}), we have the same initial conditions as in the Sod shock tube problem, but with a constant non-zero and non-negligible velocity compared to the speed of light:
\begin{equation*}
    \begin{bmatrix}
        \rho \\
        u \\
        p
    \end{bmatrix}_L
    =
    \begin{bmatrix}
        1 \\
        0.5 \\
        1
    \end{bmatrix},
    \quad
    \begin{bmatrix}
        \rho \\
        u \\
        p
    \end{bmatrix}_R
    =
    \begin{bmatrix}
        0.125 \\
        0.5 \\
        0.1
    \end{bmatrix},
\end{equation*}
with $\gamma=5/3$. The solution domain is $\left(x,t \right) = \left[0,1.5 \right] \times \left[0,0.8 \right]$, with the initial discontinuity located at $x=0.5$.

On the other hand, the second problem (\textit{problem 2}) corresponds to the following initial conditions:
\begin{equation*}
\begin{bmatrix}
\rho \\
u \\
p
\end{bmatrix}_L
=
\begin{bmatrix}
1 \\
0.5 \\
0.1 \\
\end{bmatrix},
\quad
\begin{bmatrix}
\rho \\
u \\
p
\end{bmatrix}_R
=
\begin{bmatrix}
1 \\
0 \\
1
\end{bmatrix},
\end{equation*}
with $\gamma=5/3$, with the same solution domain and position of the initial discontinuity. For this problem,  Ferrer-Sánchez \emph{et al.} encountered the greatest difficulties.  In particular, their approach provides sharp transitions across the discontinuities for this problem, but the jump conditions, especially for the density, are not correctly captured.

Figure~\ref{fig:rel_hlle} shows close agreement with the exact Riemann solutions in the wave positions, intermediate states and discontinuity amplitudes. In particular, the compressed density plateau in problem 2 is recovered accurately, while the shock and contact remain sharply represented.

\begin{figure*}[t!]
    \centering
    \includegraphics[width=.9\linewidth]{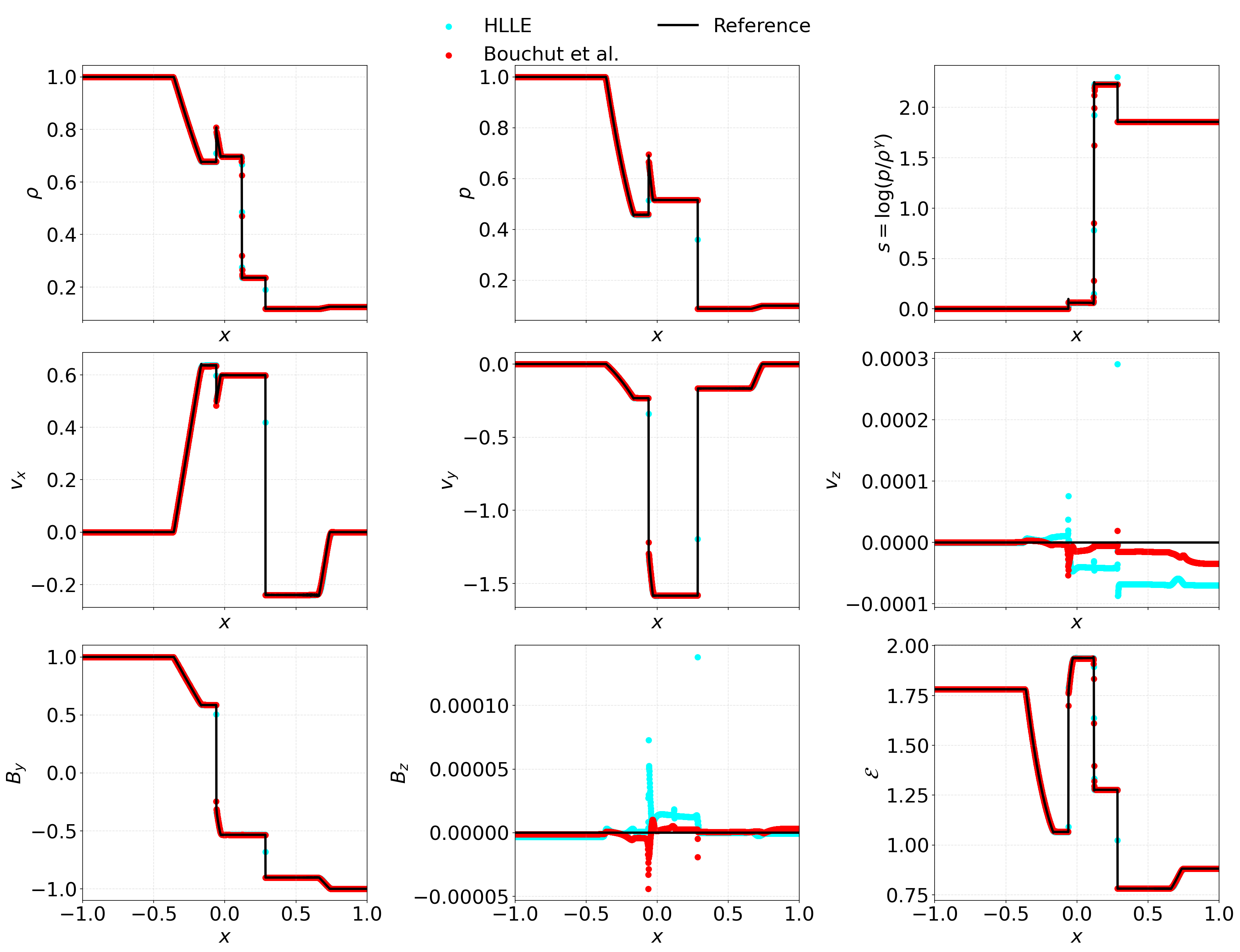}
    \caption{Brio--Wu shock tube problem: solution obtained for $t=0.2$ and $2000$ uniformly spaced points with the PINN considering the HLLE and Bouchut et al. relaxation systems. From left
    to right and top to bottom are shown, respectively, the density, pressure, entropy, velocity field components along the $x$-, $y$-axis and $z$-axis, magnetic field components along the $y$- and $z$- components, and total energy density. The reference solution, shown as a black dashed line, is computed using Athena++ \cite{Stone2020} on a uniform grid of 8192 cells, with the HLL-Discontinuities (HLLD) Riemann solver \cite{Miyoshi2005}, piecewise parabolic reconstruction in characteristic variables, and third-order Runge–Kutta time integration.}
    \label{fig:brio_wu_hlle}
\end{figure*}

\subsection{Ideal MHD}

As a final one-dimensional application, we consider ideal 
magnetohydrodynamics (MHD), which provides a substantially richer characteristic structure than hydrodynamics.
In the ideal MHD case, it is also assumed that the fluid is perfectly conducting. In this case, the fluid evolution can be written again as a system of conservation laws. In $1$D, the vector of conserved variables and its corresponding vector flux are given as
\begin{equation}
    \mathbf{U} =
    \begin{pmatrix}
    \rho \\
    \rho u_x \\
    \rho \mathbf{u}_\perp \\
    \mathbf{B}_\perp \\
    \mathcal{E}
    \end{pmatrix},
    \;
    \mathbf{F\left(\mathbf{U} \right)}=
    \begin{pmatrix}
        \rho u_x \\
        \rho u_x^2 + p^* - B_x^2 \\
        \rho u_x\mathbf{u}_\perp - B_x \mathbf{B}_\perp \\
        u_x \mathbf{B}_\perp - B_x \mathbf{u}_\perp \\
        \left(\mathcal{E} + p^* - B_x^2 \right)u_x - \left(\mathbf{u}_\perp \cdot \mathbf{B}_\perp \right) B_x
    \end{pmatrix},
\end{equation}
where $\mathbf{u}_\perp = (u_y,u_z)^T$ and $\mathbf{B}_\perp = (B_y,B_z)^T$ are the transverse velocity and magnetic field vectors. $B_x$ is the magnetic field component in the $x$-direction, which is constant in $1$D because of the divergence-free constraint of the magnetic field. Also, the \emph{total} pressure $p^*$ is given by
\begin{equation*}
    p^{*} = p + \frac{\left| \mathbf{B} \right|^2}{2},
\end{equation*}
being $\left| \mathbf{B} \right|$ the modulus of the magnetic field, whereas the total energy density $\mathcal{E}$ is defined as 
\begin{equation*}
    \mathcal{E} = \frac{\rho \left| \mathbf{u} \right|^2}{2} + \rho e + \frac{\left| \mathbf{B} \right|^2}{2},
\end{equation*}
being $\left| \mathbf{u} \right|$ the modulus of the velocity field. 

We consider again an ideal gas (Eq.~\eqref{eq:ideal_gas}) to relate the pressure $p$ with the fluid density $\rho$ and the specific internal energy $e$. In this case, the resulting system is hyperbolic. To see the corresponding set of eigenvalues and eigenvectors we refer the reader for example to \cite{cargogallice} (see also \cite{roe1996notes}).

A general Riemann problem in ideal MHD consists of the propagation of seven waves with different speeds. Therefore, it is interesting to see whether the relaxation systems based on the HLLE Riemann solver, which decomposes the Riemann problem only in two different waves, still provide accurate PINN predictions. The Einfeldt wave-speed estimates are calculated in this case with the Roe eigenvalues provided by Cargo and Gallice in ~\cite{cargogallice}.

Although the HLLE relaxation system applies directly to ideal MHD, it requires introducing seven auxiliary flux variables, effectively doubling the number of equations. This motivates considering a more economical relaxation formulation, analogous to the Suliciu system for hydrodynamics, in which only selected components of the physical flux are relaxed.
Bouchut et al.~\cite{Bouchut2007} introduced an extension of this approach to ideal MHD based on the relaxation of the three components of the MHD stress vector $\mathbf{Q} = (p^* - B_x^2, -B_xB_y, -B_xB_z)^T$. 
Following Bouchut et al.~\cite, we replace these stresses by an auxiliary vector $\boldsymbol{\pi}=(\pi_x,\pi_y,\pi_z)^T$. We then adapt their relaxation system to the present PINN framework by introducing a finite relaxation time $\tau^*$, which drives $\boldsymbol{\pi}$ towards the physical stress vector $\mathbf Q$. Explicitly:
\begin{equation}
    \mathbf{U} =
    \begin{pmatrix}
    \rho \\
    \rho\mathbf{u} \\
    \mathbf{B}_\perp \\
    \mathcal{E}
    \end{pmatrix},
    \;
    \mathbf{F\left(\mathbf{U} \right)}=
    \begin{pmatrix}
        \rho u_x \\
        \rho u_x\mathbf{u} +\boldsymbol{\pi} \\
        u_x \mathbf{B}_\perp - B_x \mathbf{u}_\perp \\
       \mathcal{E}u_x + \mathbf{u} \cdot \boldsymbol{\pi}
    \end{pmatrix},
\end{equation}
together with the following set of equations for the vector $\boldsymbol{\pi}$:
\begin{equation}\label{eq:dpidt}
    \tau^* \left(\frac{\partial \boldsymbol{\pi}}{\partial t} + u_x \frac{\partial \boldsymbol{\pi}}{\partial x} + \mathcal{A} \frac{\partial \mathbf{u}}{\partial x} \right) = \mathbf{Q} - \boldsymbol{\pi},
\end{equation}
where
\begin{equation*}
    \mathcal{A} = \frac{1}{\rho}
    \begin{bmatrix}
        c_b^2 + \left| \mathbf{b} \right|^2 & - c_a \mathbf{b}^T \\
        -c_a \mathbf{b} & c_a^2 \mathbf{I}_2.
    \end{bmatrix}
\end{equation*}
Here, $c_a$, $c_b$, and $\mathbf b$ are relaxation parameters associated with the Alfvénic, acoustic, and transverse magnetic contributions, respectively. Their values determine the characteristic speeds and the dissipative properties of the extended system.
$\mathbf{I}_n$ denotes the $n \times n$ identity matrix, and $\left| \mathbf{b} \right|$ the modulus of $\mathbf{b}$.  

A Chapman-Enskog analysis provides conditions on the relaxation parameters that ensure a non-negative leading-order viscosity. Following the approach of Bouchut et al.~\cite{Bouchut2007}, we adopt a simplified set of sufficient conditions, derived in Appendix~\ref{app:bouchut}, given by
\begin{align*}
    c_b^2 +  \left| \mathbf{b} \right|^2 &\geq \rho^2 a^2 + \rho \left| \mathbf{B} \right|^2, \\
    c_a^2 & \geq \rho \left| \mathbf{B} \right|^2, \\
    \mathbf{b} &= \kappa \frac{\rho B_x \mathbf{B}_\perp}{c_a}, \quad \kappa \in [0,2].
\end{align*}
To construct the matrix $\mathcal{A}$, we evaluate the relaxation parameters using the left and right states as follows:
\begin{align}
c_b^2 +  \left| \mathbf{b} \right|^2 &= \max\left(\rho_L^2 a_L^2 + \rho_L \left|\mathbf{B}_L\right|^2,
\rho_R^2 a_R^2 + \rho_R \left|\mathbf{B}_R\right|^2\right), \\
c_a^2 &= \max\left(\rho_L \left|\mathbf{B}_L\right|^2, \rho_R \left|\mathbf{B}_R\right|^2\right), \\
c_a\mathbf{b} &= \rho B_x\mathbf{B}_\perp.
\end{align}

We will consider again two well-known examples. The first one corresponds to the Brio--Wu test \cite{BrioWu1988MHD}, whose initial conditions is given by
\begin{equation}
    \begin{bmatrix}
        \rho \\
        u_x \\ 
        u_y \\ 
        u_z \\ 
        B_y \\ 
        B_z \\ 
        p
    \end{bmatrix}_L
    = \begin{bmatrix}
        1 \\
        0 \\
        0 \\
        0 \\
        1\\
        0 \\
        1
    \end{bmatrix},
    \quad 
    \begin{bmatrix}
        \rho \\
        u_x \\ 
        u_y \\ 
        u_z \\ 
        B_y \\ 
        B_z \\ 
        p
    \end{bmatrix}_R
    = \begin{bmatrix}
        0.125 \\
        0 \\
        0 \\
        0 \\
        -1 \\
        0 \\
        0.1
    \end{bmatrix},
\end{equation}
The equation of state corresponds to an ideal gas with $\gamma = 2$, and the magnetic field in the $x$-direction is fixed to $B_x = 0.75$. The PINN is trained to approximate the solution in the spacetime domain $(x,t) \in [-1,1]\times[0,0.2]$. 

\begin{figure*}[t!]
    \centering
    \includegraphics[width=.9\linewidth]{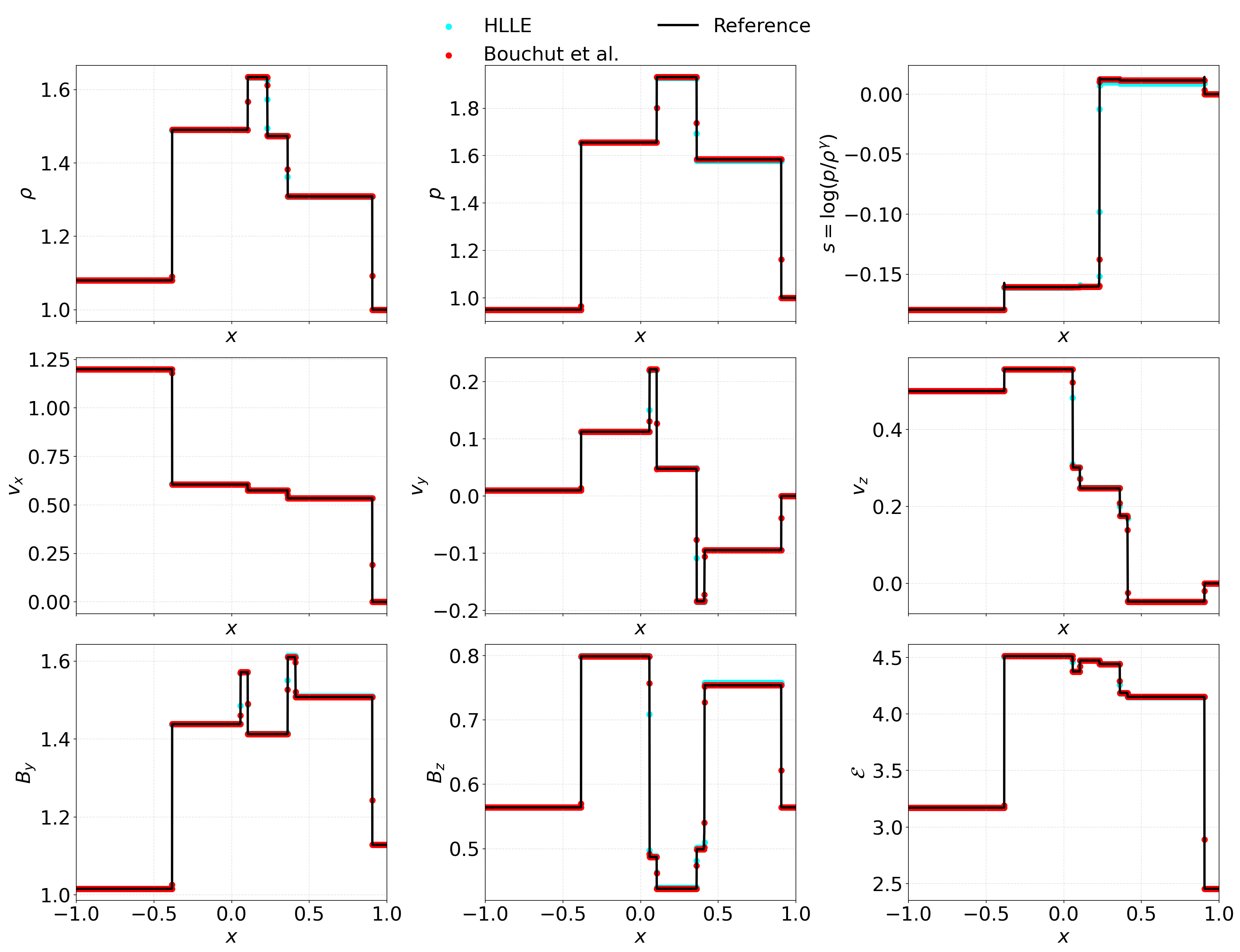}
    \caption{Same as Fig.~\ref{fig:brio_wu_hlle} for the Dai-Woodward problem. The solution is evaluated at $t=0.4$.}
    \label{fig:dai_woodward_hlle}
\end{figure*}

It is well known that, unlike the Euler equations, 
the MHD characteristic fields are not globally genuinely nonlinear, allowing not only shocks and rarefactions, but also \emph{compound} wave structures to occur, where
a shock wave is directly attached to a rarefaction wave. 
The Brio--Wu shock tube problem is in fact a well-known example of such a case. Since a crucial aspect of the proposed methodology is to apply a nonzero relaxation time \emph{only} in regions undergoing fluid compression, it is interesting to assess whether this approach can accurately capture these compound waves.

Figure~\ref{fig:brio_wu_hlle} shows the corresponding PINN predictions for this problem. As we can notice, the predictions with both HLLE and Bouchut et al. relaxation systems are again highly accurate, and particularly the standard coplanar compound-wave reference solution is also well resolved. As an additional consistency check, the components that should remain identically zero, $u_z$ and $B_z$, are recovered at the level of only $\sim 10^{-4}$, while the entropy proxy $s=\log\left(p/\rho^\gamma\right)$ also closely follows the reference solution.

From this example, we see that an explicit decomposition into all characteristic fields is therefore unnecessary. For both relaxation systems, the resulting nonlinear equilibrium flux retains the full MHD system, while the different wave-speed approximations determine the corresponding relaxation coefficients and the viscosity introduced \emph{only} in regions of shock formation.

To end with the $1$D tests, we also consider the well-known Dai--Woodward MHD shock tube test \citep{DaiWoodward1998DivergenceFreeMHD}, corresponding to the following initial conditions
\begin{equation}
    \begin{bmatrix}
        \rho \\
        u_x \\ 
        u_y \\ 
        u_z \\ 
        B_y \\ 
        B_z \\ 
        p
    \end{bmatrix}_L
    = \begin{bmatrix}
        1.08 \\
        1.2 \\
        0.01 \\
        0.5 \\
        \frac{3.6}{\sqrt{4 \pi}} \\
        \frac{2}{\sqrt{4 \pi}} \\
        0.95
    \end{bmatrix},
    \quad 
    \begin{bmatrix}
        \rho \\
        u_x \\ 
        u_y \\ 
        u_z \\ 
        B_y \\ 
        B_z \\ 
        p
    \end{bmatrix}_R
    = \begin{bmatrix}
        1 \\
        0 \\
        0 \\
        0 \\
        \frac{4}{\sqrt{4 \pi}} \\
        \frac{2}{\sqrt{4 \pi}} \\
        1
    \end{bmatrix},
\end{equation}
together with an ideal equation of state with $\gamma = 5/3$, and $B_x = 2/\sqrt{4 \pi}$. We train the PINN to approximate the solution over the domain $(x,t) \in [-1,1]\times[0,0.4]$.

Unlike the Brio-Wu problem, for which $u_z=B_z=0$ and only five characteristic waves are present, the Dai--Woodward test activates the full seven-wave structure of the ideal MHD system. Therefore, it provides a more stringent test of the ability of the relaxation approach to capture the complete characteristic structure of the MHD. 

The corresponding results are shown in Fig.~\ref{fig:dai_woodward_hlle}. For this problem, we used the more conservative Davis wave-speed estimates~\eqref{eq:davis} for the HLLE relaxation system, as the training process did not consistently converge with the Einfeldt velocities.  The agreement remains excellent despite the activation of the full seven-wave structure, though, showing that the two-wave HLLE relaxation formulation can recover the complete MHD wave pattern without introducing additional characteristic decomposition or problem-specific modifications. The PINN prediction obtained with the relaxation system of Bouchut et al. is also highly accurate, indicating that relaxing every component of the original physical flux is not necessary to achieve good agreement with the reference solution.

Taken together, these one-dimensional MHD tests show that the simple two-wave relaxation formulation is sufficient to reproduce complex five- and seven-wave Riemann structures with high accuracy. Nevertheless, multidimensional flows containing contact interactions and vortical structures provide a more stringent test of numerical dissipation, for which more selective relaxation systems may offer a significant advantage.

\subsection{2D problems}\label{sec:2D}
We now assess the performance of our relaxation-system approach for multidimensional problems by considering two-dimensional flows. As described in Sec.~\ref{sec:multidimensional}, this extension can be readily implemented by adapting the one-dimensional codes used in the preceding sections. The flexibility of PINNs in accommodating different systems of differential equations, together with their mesh-free formulation, makes them an attractive framework for multidimensional applications. The results given in this section will be compared with high-resolution finite-volume reference solutions.
In addition to testing the multidimensional extension itself, these problems allow us to assess more directly the effect of the relaxation-induced viscosity on contact discontinuities, shear layers, and vortical structures.

\subsubsection{2D Euler equations}
We first consider the two-dimensional Euler equations. The vector of conserved variables and the corresponding flux matrix is given by
\begin{equation}
   \mathbf{U} =
\begin{pmatrix}
\rho \\
\rho \mathbf{u} \\
\mathcal{E}
\end{pmatrix},
\; 
\mathbf{F}_n(\mathbf{U}) 
=
\begin{pmatrix}
    \rho u_j \\
    \rho \mathbf{u}u_j + p \mathbf{e}_j \\
    \left(\mathcal{E} + p \right) u_j
\end{pmatrix},
\quad n=x,y
\end{equation}
where $\mathbf{u} = (u_x,u_y)^T$ is the velocity vector and $\mathbf{e}_n$ denotes the unit vector along the $n$-th coordinate direction.  The total energy density is defined now as
\begin{equation}
\mathcal{E} = \frac{1}{2}\rho  \left| \mathbf{u} \right|^2 + \rho e.
\end{equation}
Here, $ \left| \mathbf{u} \right|^2 = u_x^2  + u_y^2 $, whereas the specific internal energy $e$ is related to the density $\rho$ and pressure $p$ through an equation of state (EoS), $p = p(\rho,e)$. As in the one-dimensional problems, we adopt the ideal-gas EoS given by Eq.~\eqref{eq:ideal_gas}.

\begin{figure*}[!p]
    \centering

    \includegraphics[
        width=.9\textwidth]{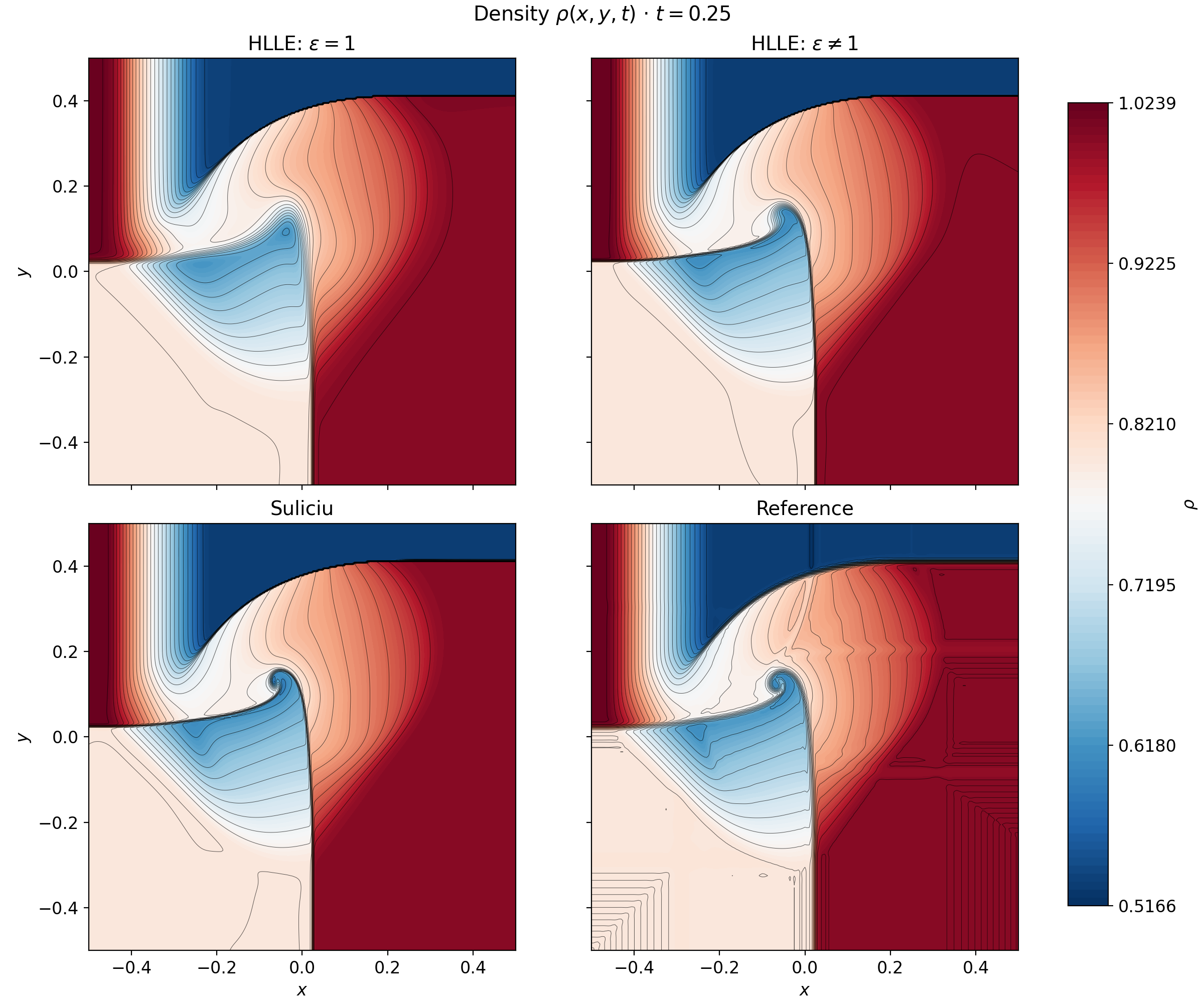}
    \caption{Density at $t=0.25$ for the 2D Riemann problem. From left to right and top to bottom: HLLE with $\varepsilon=1$, HLLE with the $\varepsilon$-curriculum, the Suliciu-type relaxation system, and the high-resolution reference solution. Among the PINN predictions, the Suliciu-type formulation produces the sharpest contact interfaces and a clearly developed vortex. All PINN cases use the same architecture (6 layers of 40 neurons each), 30000 training iterations, and 20000 random training points uniformly distributed in the solution space-time domain.}
    \label{fig:2D_Riemann_euler_equations}

    \vspace{1em}

    \includegraphics[
        width=.9\textwidth]{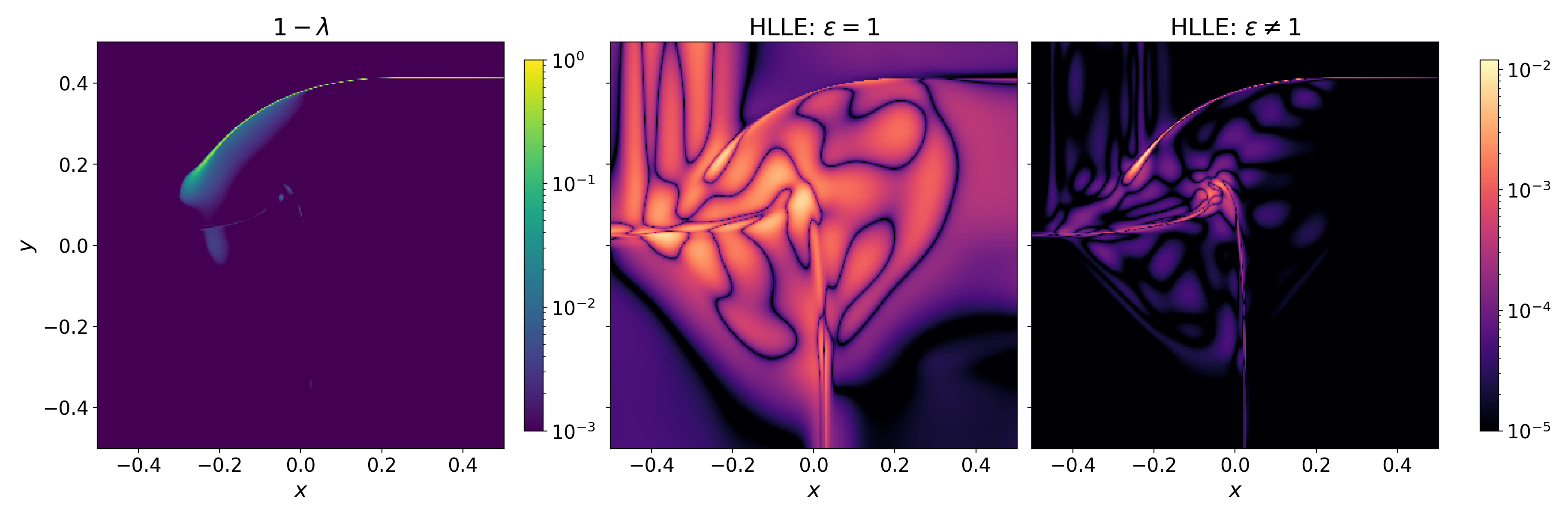}
    \caption{Colormap of $1-\lambda$ (left panel) and residuals of the component of $\mathbf{S}^{(x)}_\Theta = \mathbf{V}_\Theta - \mathbf{F}_x(\mathbf{U}_\Theta)$ associated with the $x$-momentum flux in the HLLE relaxation system, evaluated using the PINN predictions obtained with $\varepsilon=1$ (middle panel) and $\varepsilon\neq1$ (right panel).}
    \label{fig:residuals_equilibrium}
\end{figure*}

We start by considering the $2$D Riemann problem given by the following initial conditions:
\begin{equation*}
    \mathbf{q}(x,y,0)=
\begin{cases}
(0.53,0.1,0.1,0.4)^T, & x \geq 0, \; y \geq 0, \\
(1.02,-0.62,0.1,1)^T, & x < 0, \; y \geq 0, \\
(0.8,0.1,0.1,1)^T, & x < 0, \; y < 0, \\
(1,0.1,0.83,1)^T, & x \geq 0, \; y < 0,
\end{cases}
\end{equation*}
where $\mathbf{q} = (\rho,u_x,u_y,p)^T$. This configuration corresponds to Problem 16 of Kurganov and Tadmor~\cite{Kurganov_Tadmor}. Following~\cite{urban2025approximate}, we consider the space–time domain $(x,y,t) \in [-0.5,0.5]^2 \times [0,0.25]$.

The initial configuration generates a shock wave at the interface between the first and fourth quadrants, a rarefaction wave between the first and second quadrants, and two contact discontinuities, one between the second and third quadrants and the other between the third and fourth quadrants. A central vortex arises as a result of the interaction between the two contact discontinuities. 
Because this vortex is generated by shear and contact interactions rather than by compression, its preservation provides a particularly sensitive diagnostic of the artificial viscosity introduced by the method away from shocks.
The bottom right panel of Fig.~\ref{fig:2D_Riemann_euler_equations} shows the density reference solution for this case, obtained with a $2$D numerical solver~\cite{hypar2023} based on a fifth-order Weighted Essentially Non-oscillatory\cite{LIU1994200} (WENO) scheme combined with a third-order strong stability preserving Runge-Kutta method
using a uniform grid of \(200\times 200\) cells.

Fig.~\ref{fig:2D_Riemann_euler_equations} compares the density predictions obtained with the HLLE relaxation system and the Suliciu-type formulation. For HLLE, enforcing the equilibrium conditions $\mathbf{S}^{(i)}_\Theta=0$ more strongly away from compressive regions by setting $\varepsilon \neq 1$—in this case, decreasing $\varepsilon$ from $0.1$ to $0.01$ through the curriculum strategy—clearly improves the resolution of both contact discontinuities and the central vortex compared with the prediction obtained using $\varepsilon=1$ throughout the training process. To assess this effect, Fig.~\ref{fig:residuals_equilibrium} compares the $x$-momentum flux component of the equilibrium residual $\mathbf{S}_\Theta^{(x)}$ obtained with the two training strategies. The left panel also shows a colormap of $1-\lambda$, highlighting the regions where compression occurs, which coincide with the location of the shock. 
Away from these compressive regions, the residuals obtained with the $\varepsilon$-curriculum are substantially smaller than for 
$\varepsilon=1$. 
The reduced magnitude of the displayed equilibrium residual shows that reweighting improves enforcement of this flux component away from the main compressive region. Its spatial distribution is consistent with the improved contact and vortex structure 
in Fig.~\ref{fig:2D_Riemann_euler_equations}.

A more substantial improvement is obtained with the Suliciu-type relaxation system. We introduce a single scalar
auxiliary pressure $\pi$, which replaces $p$ in the momentum
and energy fluxes in both coordinate directions and satisfies
\begin{equation}
\tau^*
\left(
\frac{\partial \pi}{\partial t}
+\mathbf{u}\cdot\nabla\pi
+\frac{c^2}{\rho}\nabla\cdot\mathbf{u}
\right)
= p-\pi.
\label{eq:suliciu_2d}
\end{equation}
This equation reduces to the equilibrium condition $\pi=p$
wherever $\tau^*=0$. A Chapman-Enskog expansion again reveals that the parameter $c$ should also satisfy the inequality~\eqref{eq:stability_suliciu} to ensure numerical stability, so we use Eq.~\eqref{eq:c_suliciu} to define its value. We calculate the left and right states along the pressure gradient, as described in Sec.~\ref{sec:multidimensional}.

The Suliciu-type formulation produces a larger improvement than equilibrium-residual reweighting alone. Relative to both HLLE predictions, the contact interfaces are substantially sharper, and their interaction generates a more clearly developed rolled-up structure. Compared with the $200\times200$ WENO solution, the Suliciu-PINN also appears to represent the shock and contact interfaces more sharply, with fewer visible oscillatory features in the surrounding flow. The WENO calculation, however, resolves some of the finer structure within the vortex core more completely. The comparison therefore reveals different strengths in different regions: pressure relaxation improves the representation of contacts and shear-driven structures within the PINN framework, while the present figure does not establish an overall accuracy ranking against the finite-volume calculation.

\subsubsection{2D ideal MHD equations}

As a final application, we consider the two-dimensional equations
of ideal MHD. In this case, both the velocity and magnetic field
retain their three components,
$\mathbf{u}=(u_x,u_y,u_z)^T$ and
$\mathbf{B}=(B_x,B_y,B_z)^T$, although all quantities depend
only on $(x,y,t)$. The vector of conserved variables and the
corresponding fluxes can be written as
\begin{equation}\label{eq:2DMHD}
    \mathbf{U} =
    \begin{bmatrix}
        \rho \\
        \rho\mathbf{u} \\
        \mathbf{B} \\
        \mathcal{E}
    \end{bmatrix},
    \quad
    \mathbf{F}_n(\mathbf{U}) =
    \begin{bmatrix}
        \rho u_n \\
        \rho\mathbf{u}u_n + p^*\mathbf{e}_n
        - B_n\mathbf{B} \\
        u_n\mathbf{B} - B_n\mathbf{u} \\
        (\mathcal{E}+p^*)u_n
        -(\mathbf{u}\cdot\mathbf{B})B_n
    \end{bmatrix},
\end{equation}
with $n=x,y$. The total pressure $p^*$ and energy density $\mathcal{E}$ retain the definitions introduced for the one-dimensional MHD system. The EoS corresponds again to an ideal gas~\eqref{eq:ideal_gas}, with $\gamma = 1.4$. 

An additional requirement in multiple dimensions is the
solenoidal constraint on the magnetic field,
\begin{equation}\label{eq:divB}
    \nabla\cdot\mathbf{B}
    =
    \frac{\partial B_x}{\partial x}
    +
    \frac{\partial B_y}{\partial y}
    =0.
\end{equation}
Unlike the one-dimensional case, where this condition simply
requires a constant $B_x$, it must now be explicitly enforced
during training. We therefore augment the PDE residual
vector~\eqref{eq:rD_2D_final} with the additional residual
$\nabla\cdot\mathbf{B}$, multiplied by a factor of $10$ to
increase its relative contribution to the loss function.

To assess the performance of the method, we consider the
classical two-dimensional \footnote{Actually, this is usually called 2.5D because it involves all three components of the magnetic and velocity fields} MHD rotor problem~\cite{BalsaraSpicer}.
This test describes a dense, rapidly rotating fluid embedded
in a lighter, initially stationary medium and threaded by
a uniform magnetic field. 
Magnetic tension brakes the rotor and transfers angular momentum to the ambient medium through torsional Alfvén disturbances
The problem therefore provides
a demanding test of the coupling between fluid motion and
magnetic stresses, as well as of the enforcement of the
divergence-free constraint.

The initial density and velocity profiles are specified in
terms of the radial coordinate $r=\sqrt{x^2+y^2}$ as
\begin{equation*}
    \rho(r,0)=
    \begin{cases}
        10, & r\leq r_0,\\
        1+9f(r), & r_0<r<r_1,\\
        1, & r\geq r_1,
    \end{cases}
\end{equation*}
and
\begin{equation*}
    u_\phi(r,0)=
    \begin{cases}
        u_0 r/r_0, & r\leq r_0,\\
        u_0 f(r), & r_0<r<r_1,\\
        0, & r\geq r_1,
    \end{cases}
\end{equation*}
where
\begin{equation*}
    f(r)=\frac{r_1-r}{r_1-r_0},
    \qquad
    r_0=0.1,\quad r_1=0.115,\quad u_0=2.
\end{equation*}

The Cartesian velocity components follow from
\begin{equation*}
    u_x=-u_\phi\frac{y}{r},
    \qquad
    u_y=u_\phi\frac{x}{r},
    \qquad
    u_z=0,
\end{equation*}
with $u_x=u_y=0$ at $r=0$. Finally, the magnetic field
and gas pressure are initially uniform,
\begin{equation*}
    \mathbf{B}(x,y,0)
    =
    \left(\frac{5}{\sqrt{4\pi}},0,0\right)^T,
    \qquad
    p(x,y,0)=1.
\end{equation*}
Exploiting the scale invariance of ideal MHD, we trained the PINN by reescaling the initial density, pressure, and magnetic field by $1/10$, $1/10$, and \(1/\sqrt{10}\), respectively, 
to reduce the range of magnitudes represented during training.
~\cite{wang2023expert}.

Motivated by the improvements obtained with the Suliciu relaxation system for the Euler equations, we introduce a novel extension of the relaxation system of Bouchut et al. to two-dimensional ideal MHD. Here, we outline the main features of this formulation and refer the reader to Appendix~\ref{app:bouchut2D} for a detailed discussion and derivation of the equations presented below.

As in the one-dimensional case, our approach relaxes the MHD stresses entering the fluxes. In two spatial dimensions, these are collected in the matrix
\begin{equation*}
    \mathsf{Q}=
    \begin{pmatrix}
        p^*-B_x^2 & -B_xB_y\\
        -B_yB_x   & p^*-B_y^2\\
        -B_zB_x   & -B_zB_y
    \end{pmatrix}.
\end{equation*}
Its columns define the three-component stress vectors $\mathbf{Q}^{(x)}$ and $\mathbf{Q}^{(y)}$, which enter the momentum and energy fluxes in the corresponding spatial directions. For smooth ideal MHD solutions satisfying $\nabla\cdot\mathbf{B}=0$, these vectors obey
\begin{equation}\label{eq:dQdt_maintext}
\frac{\partial \mathbf{Q}^{(n)}}{\partial t} + \left(\mathbf{u} \cdot \nabla \right) \mathbf{Q}^{(n)} 
+\mathcal{A}^{(n)}\frac{\partial \mathbf{u}}{\partial x} + \mathcal{B}^{(n)}\frac{\partial \mathbf{u}}{\partial y}
=0,
\end{equation}
where $\mathcal{A}^{(n)}$ and $\mathcal{B}^{(n)}$ are $3\times3$ coefficient matrices defined by
\begin{equation*}
    \mathcal{A}^{(n)}_{ij}
    =\mathcal{C}^{(n,x)}_{ij},
    \qquad
    \mathcal{B}^{(n)}_{ij}
    =\mathcal{C}^{(n,y)}_{ij},
\end{equation*}
with
\begin{equation*}
\begin{split}
\mathcal{C}^{(n,k)}_{ij}=
    &(\rho a^2+\left| \mathbf{B} \right|^2)\delta_{in}\delta_{jk}
    -2B_iB_n\delta_{jk}\\
    &-\delta_{in}B_jB_k
    +B_iB_k\delta_{jn}
    +B_nB_k\delta_{ij}.
\end{split}
\end{equation*}
Here, $i,j\in{x,y,z}$ and $n,k\in{x,y}$. Explicit expressions for these matrices are provided in Appendix~\ref{app:bouchut2D}.

The conserved state is still given by Eq.~\eqref{eq:2DMHD}.
The relaxed flux in direction $n$ is
\[
\mathbf{F}_n^{\mathrm{rel}}(\mathbf{U},\boldsymbol{\pi}^{(n)})
=
\begin{bmatrix}
\rho u_n \\
\rho\mathbf{u}u_n + \boldsymbol{\pi}^{(n)} \\
u_n\mathbf{B} - B_n\mathbf{u} \\
\mathcal{E}u_n + \mathbf{u}\cdot\boldsymbol{\pi}^{(n)}
\end{bmatrix},
\qquad n=x,y.
\]

The auxiliary vectors evolve according to
\begin{align*}
\tau^* \left(D_t\boldsymbol{\pi}^{(x)}
+\tilde{\mathcal{A}}^{(x)}
    \frac{\partial\mathbf{u}}{\partial x}
+\mathcal{B}^{(x)}
    \frac{\partial\mathbf{u}}{\partial y}
\right)
&=\mathbf{Q}^{(x)}
    -\boldsymbol{\pi}^{(x)},\\
\tau^* \left(D_t\boldsymbol{\pi}^{(y)}
+\mathcal{A}^{(y)}
    \frac{\partial\mathbf{u}}{\partial x}
+\tilde{\mathcal{B}}^{(y)}
    \frac{\partial\mathbf{u}}{\partial y}
\right)
&=
    \mathbf{Q}^{(y)}
    -\boldsymbol{\pi}^{(y)},
\end{align*}
with $D_t \equiv \partial_t + \mathbf{u} \cdot \nabla$. For each spatial direction, we introduce a set of parameters $(c_{a,n},c_{b,n},\mathbf{b}^{(n)})$ analogous to those of the one-dimensional relaxation system of Bouchut et al. 
These parameters define the modified matrices
\begin{align}
    \tilde{\mathcal{A}}^{(x)} =
    \frac{1}{\rho}
    \begin{bmatrix}
        c_{b,x}^2 + \left|\mathbf{b}^{(x)}\right|^2
        & -c_{a,x}b_y^{(x)}
        & -c_{a,x}b_z^{(x)} \\
        -c_{a,x}b_y^{(x)}
        & c_{a,x}^2
        & 0 \\
        -c_{a,x}b_z^{(x)}
        & 0
        & c_{a,x}^2
    \end{bmatrix}, \\
    \tilde{\mathcal{B}}^{(y)} =
    \frac{1}{\rho}
    \begin{bmatrix}
        c_{a,y}^2
        & -c_{a,y}b_x^{(y)}
        & 0 \\
        -c_{a,y}b_x^{(y)}
        & c_{b,y}^2 + \left|\mathbf{b}^{(y)} \right|^2
        & -c_{a,y}b_z^{(y)} \\
        0
        & -c_{a,y}b_z^{(y)}
        & c_{a,y}^2
    \end{bmatrix},
\end{align}
with $\mathbf{b}^{(x)}=(b_y^{(x)},b_z^{(x)})^T$ and $\mathbf{b}^{(y)}=(b_x^{(y)},b_z^{(y)})^T$. Thus, we apply the one-dimensional Bouchut-type formulation to each stress vector in the direction of its associated flux, while retaining the original coupling terms involving derivatives in the other direction.
We use the selective relaxation time $\tau^*=\tau(1-\lambda)$ in training. 

Appendix~\ref{app:bouchut2D} explains the sufficient conditions for
nonnegative entropy production at first order in the
Chapman-Enskog expansion. 
For the numerical prescription, we use
\begin{align}
c_{b,n}^2+|\mathbf{b}^{(n)}|^2
&=
\max\left(
\rho_L^2a_L^2+\rho_L |\mathbf{B}_L|^2,
\rho_R^2a_R^2+\rho_R |\mathbf{B}_R|^2
\right),\\
c_{a,n}^2
&=
\max\left(
\rho_L |\mathbf{B}_L|^2,
\rho_R |\mathbf{B}_R|^2
\right),\\
c_{a,n}\mathbf{b}^{(n)}
&=\rho B_n\mathbf{B}_{\perp n},
\end{align}
where $n=x,y$, $\mathbf{B}_{\perp x}=(B_y,B_z)^T$ and $\mathbf{B}_{\perp y}=(B_x,B_z)^T$, and the left and right states are evaluated along the corresponding coordinate direction.

\begin{figure*}[!p]
    \centering
    \includegraphics[width=0.9\linewidth]{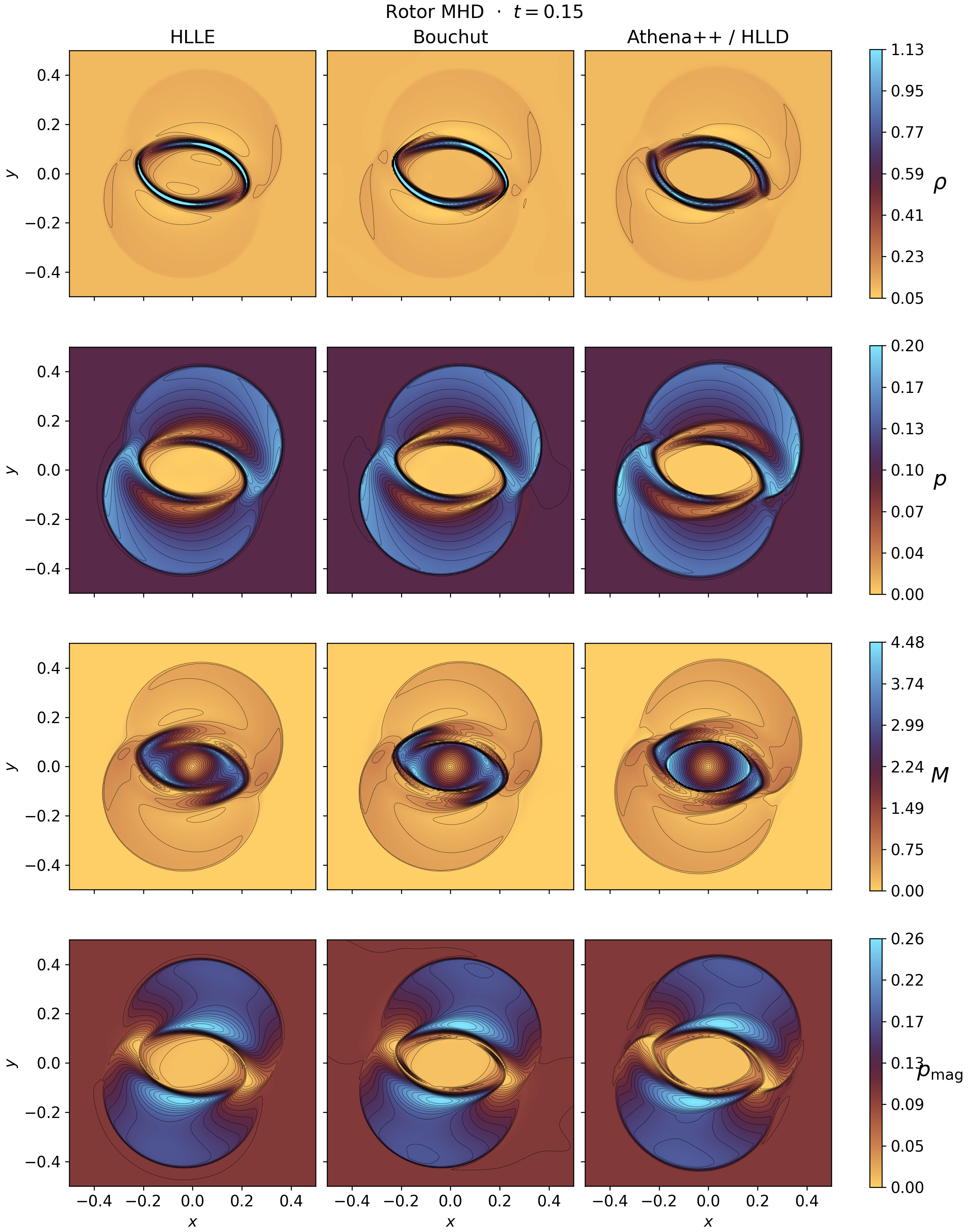}
\caption{Comparison of the two-dimensional ideal-MHD rotor solutions
at $t=0.15$. The columns show the HLLE PINN, the extended Bouchut
PINN, and the Athena++ solution computed on a $200\times200$ grid
with the HLLD solver. All three columns use the same normalization.
From top to bottom, the rows show the rescaled density
$\rho'=\rho/10$, the rescaled gas pressure $p'=p/10$, the sonic
Mach number $M=|\mathbf{u}|/a$, and the rescaled magnetic pressure
$p_{\mathrm{mag}}'=|\mathbf{B}'|^2/2=p_{\mathrm{mag}}/10$, where
$\mathbf{B}'=\mathbf{B}/\sqrt{10}$ and
$p_{\mathrm{mag}}=|\mathbf{B}|^2/2$. The sound speed
$a=\sqrt{\gamma p'/\rho'}=\sqrt{\gamma p/\rho}$ and the velocity
$\mathbf{u}$ are unchanged by the rescaling, so $M$ is unchanged.
Each row uses a shared color scale.}
    \label{fig:rotor}
\end{figure*}

Figure~\ref{fig:rotor} shows the density, gas pressure ($p$), sonic Mach number, and magnetic pressure at \(t=0.15\) for the two PINN predictions and the Athena++ \cite{Stone2020} reference solution. The hyperparameters chosen for this problem are summarized in Appendix~\ref{app:hyperparameters} and Table \ref{tab:hyperparameters}. 
Both PINNs reproduce the tilted, approximately elliptical rotor and
the broad extent of the surrounding fronts. In the gas-pressure
panels, both recover the low-pressure interior and the overall shape
of the upper and lower fronts. The extended Bouchut formulation
more clearly separates the inner elliptical Mach-number contours
from the surrounding band, in closer visual agreement with the
Athena++ solution. Local differences persist along the inner
elliptical boundary, and both PINNs produce smoother junctions
where the upper and lower fronts meet on either side of the rotor. The $L_2$ norm of f the solenoidal constraint~\eqref{eq:divB} obtained with both HLLE and Bouchut relaxation systems is $\sim 3 \times 10^{-3}$.

\section{Conclusions}

In this work, we have developed a general relaxation-system framework for PINNs applied to nonlinear hyperbolic conservation laws. The main idea is to replace the original conservation laws by an enlarged relaxation system in which auxiliary variables approximate the physical fluxes. This formulation establishes a direct connection between PINNs and classical approximate Riemann solvers, allowing different relaxation systems to be incorporated within essentially the same neural network framework while retaining a clear interpretation in terms of numerical viscosity.

Two modifications are particularly important for making this approach practical. First, the relaxation parameters are determined locally from neighboring neural network predictions, rather than from global a priori estimates of the characteristic speeds. This makes the amount of dissipation adaptive to the local solution and avoids the excessive viscosity associated with global bounds. Second, we introduce a selective relaxation strategy in which the relaxation time is suppressed outside compressive regions. Together with the additional rescaling of the equilibrium residuals, this substantially reduces artificial diffusion away from shocks. 
The calibration performed with the Sod and Lax shock tubes further shows that both ingredients benefit from a curriculum strategy: the relaxation time $\tau$ is gradually reduced to approach lower-viscosity solutions, while $\varepsilon$ is decreased to enforce more strongly the equilibrium condition between the auxiliary and physical fluxes. This double curriculum provides a useful compromise between the regularization required during the initial stages of training and the accuracy sought at convergence.

The comparison between different relaxation systems also clarifies the role played by their Chapman-Enskog viscosity. For the two-wave systems, lower viscosity is generally associated with sharper shock profiles, although the local eigenvalues of the Chapman-Enskog viscosity matrix cannot by themselves be regarded as a criterion for successful PINN optimization.  In particular, the HLLE formulation with Einfeldt wave-speed estimates yields accurate solutions in the reported tests despite local violations of the subcharacteristic condition. More elaborate Roe- and HLLC-type relaxation systems do not provide a corresponding improvement in robustness, whereas the Suliciu system offers a complementary advantage: its leading-order dissipation is considerably more selective and does not act directly on the contact characteristic field. In the one-dimensional comparisons, the Suliciu formulation produces narrower contacts, whereas HLLE with Einfeldt speeds produces narrower shocks; the relative global accuracy depends on the test and error norm. These results emphasize that, within a PINN, the detailed structure of the relaxation-induced viscosity can be at least as important as its overall magnitude.

The same framework extends naturally to more complex systems. In relativistic hydrodynamics, the neural network can directly output primitive variables, thereby avoiding the nonlinear primitive-variable recovery required in conventional conservative schemes. The resulting formulation closely reproduces the wave positions and intermediate states of the reference solutions for the Riemann problems considered. No substantial modification of the relaxation methodology is required beyond redefining the conserved variables, fluxes, and characteristic speeds.

The Brio-Wu and Dai-Woodward tests extend this assessment to the richer characteristic structure of ideal MHD. The HLLE-based relaxation formulation reproduces the standard coplanar compound-wave solution of the Brio–Wu problem and the full seven-wave pattern of the Dai–Woodward problem. These results demonstrate that, for the tests considered, accurate approximations can be obtained using outer wave-speed estimates to determine the relaxation coefficients, without explicitly decomposing the solution into all characteristic fields. The extension of the Suliciu relaxation system to ideal MHD proposed by Bouchut et al. also yields accurate PINN predictions for both problems. Our adaptation to the PINN framework relies on simple sufficient conditions on the relaxation parameters that ensure local dissipation. More refined choices of these parameters may further improve accuracy, but their investigation lies beyond the scope of the present work.

The multidimensional tests further highlight the importance of controlling dissipation away from shocks. For the two-dimensional Euler Riemann problem, decreasing $\varepsilon$ improves the resolution of contact discontinuities and vortical structures by enforcing equilibrium between the auxiliary and physical fluxes more strongly in non-compressive regions. The greater improvement obtained with the Suliciu-type formulation is consistent with this observation, as it confines relaxation to the pressure contributions in the momentum and energy fluxes. The smaller number of auxiliary variables may also influence optimization, although the present experiments do not distinguish between these effects. The high-resolution WENO solution still resolves some of the finer vortical structure more completely, but also exhibits small grid-scale artifacts in regions behind the shock and near the domain boundaries. The comparison therefore shows that, as in conventional Riemann-solver methods, the choice of the underlying dissipative structure matters: within the relaxation-PINN framework, more selective relaxation formulations can substantially reduce unnecessary diffusion of contact and shear modes while retaining the regularization required at shocks.

In the two-dimensional MHD rotor test, both relaxation formulations
reproduce the tilted rotor and the surrounding wave fronts. For this
test, we extended the relaxation system of Bouchut et al. to two
spatial dimensions, confining relaxation to the MHD stresses entering
the momentum and energy fluxes. At $t=0.15$, the extended Bouchut PINN
more clearly separates the inner elliptical contours of the sonic Mach
number from the surrounding band, in closer visual agreement with the
Athena++ solution. Both PINNs produce smoother junctions where the
upper and lower fronts meet on either side of the rotor.

The tests presented here show that relaxation PINNs can accurately
represent a range of hydrodynamic and ideal-MHD flows. The observed
wall-clock times are substantially longer for the PINNs in the simple
one-dimensional tests, whereas in two dimensions the difference
narrows to a factor of a few. This trend suggests that relaxation
PINNs may become more competitive as the spatial dimension increases.
The timings reflect different hardware and software stacks: the
PINNs were trained on GPUs using JAX, whereas the conventional
solvers ran on CPUs using C++ or Fortran. 
The observed ratios
therefore describe the runs reported here, and a direct comparison
of algorithmic efficiency would require benchmarks at matched
accuracy under comparable execution conditions, out of the scope of this paper. 
The trained networks also provide a compact representation of the solution over the full space-time domain. For the two-dimensional MHD rotor, the trained stress-relaxation network requires about one twentieth of the storage of a single $200\times200$ snapshot of the eight conserved variables at the same numerical precision. These results motivate
future three-dimensional benchmarks that measure wall-clock time, peak
memory, and solution storage at comparable accuracy.

\acknowledgments
JFU has been supported by the predoctoral fellowship ACIF
2023 (CIACIF/2022/014), cofunded by Generalitat Valenciana and the European 
Union through the European Social Fund. We also
acknowledge support from the Prometeo excellence
programme grant CIPROM/2022/13 funded by the
Generalitat Valenciana and from the grant PID2025-171322NB-C21, funded by MCIN/AEI/10.13039/501100011033.

\appendix 

\section{Hyperparameter choices}\label{app:hyperparameters}

Table~\ref{tab:hyperparameters} summarizes the hyperparameters used for every problem. For the $1$D Euler equations (Sod and Lax), the table shows the choices considered in Sec.~\ref{sec:riemann_solvers}. 

To improve the resolution of small-scale structures in the two-dimensional solutions, we also use random Fourier feature embeddings~\cite{tancik2020fourier}. These embeddings map the space–time coordinates to sine and cosine features with randomly sampled frequencies, facilitating the representation of fine-scale variations. Specifically, the input vector $\mathbf{x}=(t,x,y)^T$ is transformed into
\begin{equation*}
\boldsymbol{\phi}(\mathbf{x})=
\begin{bmatrix}
\cos(\mathbf{K}\mathbf{x})\\
\sin(\mathbf{K}\mathbf{x})
\end{bmatrix}
\in\mathbb{R}^{2n_k},
\end{equation*}
which is then passed to the neural network. Each entry of $\mathbf{K}\in\mathbb{R}^{n_k\times3}$ is independently sampled from a Gaussian distribution $\mathcal{N}(0,\sigma^2)$ and held fixed during training. For both two-dimensional problems considered here, we set $n_k=20$ and $\sigma^2=4$.

\begin{table*}[t!]
    \centering
    \begin{tabular}{ccccccccccccc}
         Problem & System & Arch. & $\tau_0$ & $r$ & $\alpha$ & $\varepsilon$ & $\Delta x$ & $\Delta y$ & Tot. Iters. & Iters. per set & $N_D$ & $N_B$ \\ \hline
          \multirow{4}{*}{Sod} & HLLE & 6L30N & $0.01$ & $0.94$ & $0.005$ & $0.7-0.001$ & $0.01$ & $-$ & $20000$ & $250$ & $20000$ & $1000$ \\
          & HLLC & 6L30N & $0.01$ & $0.94$ & $0.005$ & $0.7-0.001$ & $0.01$ & $-$ & $20000$ & $250$ & $20000$ & $1000$ \\
          & Roe & 6L30N & $0.01$ & $0.94$ & $0.005$ & $0.7-0.001$ & $0.01$ & $-$ & $20000$ & $250$ & $20000$ & $1000$ \\
          & Suliciu & 6L30N & $0.01$ & $0.94$ & $0.005$ & $1.0-0.001$ & $0.01$ & $-$ & $20000$ & $250$ & $20000$ & $1000$ \\ \hline
         \multirow{4}{*}{Lax} & HLLE & 6L30N & $0.01$ & $0.94$ & $0.005$ & $0.7-0.001$ & $0.01$ & $-$ & $20000$ & $250$ & $20000$ & $1000$ \\
          & HLLC & 6L30N & $0.01$ & $0.94$ & $0.005$ & $0.7-0.001$ & $0.01$ & $-$ & $20000$ & $250$ & $20000$ & $1000$ \\
          & Roe & 6L30N & $0.01$ & $0.94$ & $0.005$ & $0.7-0.001$ & $0.01$ & $-$ & $20000$ & $250$ & $20000$ & $1000$ \\
          & Suliciu & 6L30N & $0.01$ & $0.94$ & $0.005$ & $1.0-0.001$ & $0.01$ & $-$ & $20000$ & $250$ & $20000$ & $1000$ \\ \hline
          \makecell{Relativity \\ P1 } & HLLE & 6L30N & $0.01$ & $0.94$ & $0.005$ & $0.7-0.001$ & $0.01$ & $-$ & $20000$ & $250$ & $20000$ & $1000$ \\ \hline
          \makecell{Relativity \\ P2 } & HLLE & 6L30N & $0.01$ & $0.94$ & $0.005$ & $0.7-0.001$ & $0.01$ & $-$ & $20000$ & $75$ & $20000$ & $1000$ \\ \hline
          \multirow{2}{*}{Brio-Wu} & HLLE & 6L30N & $0.01$ & $0.96$ & $0.005$ & $0.3-0.01$ & $0.01$ & $-$ & $20000$ & $125$ & $25000$ & $1000$ \\ 
          & Bouchut et al. & 6L30N & $0.01$ & $0.96$ & $0.005$ & $0.3-0.01$ & $0.01$ & $-$ & $20000$ & $125$ & $25000$ & $1000$ \\ \hline
          \multirow{2}{*}{Dai-Woodward} & HLLE & 6L30N & $0.01$ & $0.97$ & $0.005$ & $0.7-0.01$ & $0.01$ & $-$ & $25000$ & $125$ & $20000$ & $1000$ \\ 
          & Bouchut et al. & 6L30N & $0.01$ & $0.97$ & $0.005$ & $0.7-0.01$ & $0.01$ & $-$ & $25000$ & $125$ & $20000$ & $1000$ \\ \hline
          \multirow{2}{*}{2D Riemann Euler} & HLLE & 6L40N & $0.01$ & $0.94$ & $0.005$ & $0.2-0.01$ & $0.01$ & $0.01$ & $30000$ & $50$ & $20000$ & $5000$ \\ 
          & Suliciu & 6L40N & $0.01$ & $0.94$ & $0.005$ & $0.2-0.01$ & $0.01$ & $0.01$ & $30000$ & $50$ & $20000$ & $5000$ \\ \hline
          \multirow{2}{*}{2D MHD rotor} & HLLE & 6L50N & $0.001$ & $0.94$ & $0.005$ & $0.1-0.005$ & $0.01$ & $0.01$ & $30000$ & $100$ & $50000$ & $10000$ \\ 
          & Bouchut et al. & 6L50N & $0.001$ & $0.94$ & $0.005$ & $0.1-0.005$ & $0.01$ & $0.01$ & $30000$ & $100$ & $50000$ & $10000$ \\ \hline
    \end{tabular}
    \caption{Hyperparameters for the different problems considered in this work. }
    \label{tab:hyperparameters}
\end{table*}

\section{Relaxation system of Bouchut et al.}\label{app:bouchut}

\subsection{Stability criteria for the 1D equations}
To derive the stability criteria associated with the relaxation formulation of the one-dimensional ideal MHD equations, we consider the Chapman–Enskog expansion
\begin{equation*}
\boldsymbol{\pi} = \mathbf{Q} + \tau \boldsymbol{\pi}^{(1)} + \mathcal{O}(\tau^2).
\end{equation*}
At zeroth order in $\tau$, we recover the ideal MHD equations. Substituting this expansion into Eq.~\eqref{eq:dpidt} and using the zeroth-order ideal MHD equations yields
\begin{equation*}
\boldsymbol{\pi} = \mathbf{Q} - \tau\mathcal{M}\frac{\partial\mathbf{u}}{\partial x}
+\mathcal{O}(\tau^2),
\end{equation*}
where
\begin{equation}
\mathcal{M} =
\begin{bmatrix}
A & \mathbf{d}^T \\
\mathbf{d} & C\mathbf{I}_2
\end{bmatrix},
\end{equation}
with
\begin{align*}
A &= \frac{c_b^2 +  \left|\mathbf{b}\right|^2}{\rho} - \left(\rho a^2 + \left|\mathbf{B}_\perp \right|^2\right), \\
C &= \frac{c_a^2}{\rho} - B_x^2, \\
\mathbf{d} &= B_x\mathbf{B}_\perp - \frac{c_a\mathbf{b}}{\rho}.
\end{align*}
Here, $ \left|\mathbf{b}\right|^2=\mathbf{b}\cdot\mathbf{b}$ and $\left|\mathbf{B}_\perp \right|^2=\mathbf{B}_\perp\cdot\mathbf{B}_\perp$.

The resulting first-order corrections to the ideal MHD equations take the form given in Eq.~\eqref{eq:disipative_cons_laws}, with the Chapman–Enskog viscosity matrix admitting the factorization
\begin{equation}
\mathbf{B}(\mathbf{U}) = \frac{1}{\rho}\mathbf{K}\mathcal{M}\mathbf{L},
\end{equation}
with
\begin{equation}
\mathbf{K} =
\begin{pmatrix}
\mathbf{0}^T \\
\mathbf{I}_3 \\
\mathbf{0}^T \\
\mathbf{0}^T \\
\mathbf{u}^T
\end{pmatrix},
\qquad
\mathbf{L} =
\begin{pmatrix}
-\mathbf{u} & \mathbf{I}_3 & \mathbf{0} & \mathbf{0} & \mathbf{0}
\end{pmatrix},
\end{equation}
where $\mathbf{0}=(0,0,0)^T$. A simple analysis of this matrix shows that its eigenvalues are four zeros, together with $\mu_0/\rho$ and $\mu_\pm/\rho$, where
\begin{align*}
&\mu_0=C, \\
&\mu_\pm=\frac{A+C\pm\sqrt{(A-C)^2+4 \left| \mathbf{d} \right|^2}}{2},
\end{align*}
being $ \left| \mathbf{d} \right|^2 = \mathbf{d} \cdot \mathbf{d}$, are the eigenvalues of $\mathcal{M}$. 

For $\rho>0$, these eigenvalues are nonnegative if and only if $\mathcal{M}$ is positive semidefinite, which requires
\begin{equation*}
A\geq0,
\qquad
C\geq0,
\qquad
\left| \mathbf{d} \right|^2\leq AC.
\end{equation*}
In terms of the relaxation parameters $(c_a,c_b,\mathbf{b})$, these conditions become
\begin{align}
&\frac{c_b^2+ \left|\mathbf{b}\right|^2}{\rho}-\left(\rho a^2+\left|\mathbf{B}_\perp \right|^2\right)\geq0,
\label{eq:condition_1} \\
&\frac{c_a^2}{\rho}-B_x^2\geq0,
\label{eq:condition_2} \\
&\left[\frac{c_b^2+ \left|\mathbf{b}\right|^2}{\rho}-\left(\rho a^2+\left| \mathbf{B}_\perp \right|^2\right)\right]
\left[\frac{c_a^2}{\rho}-B_x^2\right]
\geq
\left|B_x\mathbf{B}_\perp-\frac{c_a\mathbf{b}}{\rho}\right|^2.
\label{eq:condition_3}
\end{align}

A convenient set of sufficient conditions to satisfy these inequalities can be obtained by imposing
\begin{align}
c_b^2+ \left|\mathbf{b}\right|^2 &\geq \rho^2a^2+\rho \left| \mathbf{B} \right|^2,
\label{eq:sufficient_1}\\
c_a^2 &\geq \rho \left| \mathbf{B} \right|^2,
\label{eq:sufficient_2}
\end{align}
where $\left| \mathbf{B} \right|^2=B_x^2+\left|\mathbf{B}_\perp \right|^2$. These bounds imply that $A\geq B_x^2$ and $C\geq \left|\mathbf{B}_\perp \right|^2$, so that Eqs.~\eqref{eq:condition_1} and~\eqref{eq:condition_2} are automatically satisfied and $AC\geq B_x^2\left|\mathbf{B}_\perp \right|^2$. It therefore suffices to impose
\begin{equation*}
\left|B_x\mathbf{B}_\perp-\frac{c_a\mathbf{b}}{\rho}\right|^2
\leq B_x^2\left|\mathbf{B}_\perp \right|^2
\end{equation*}
to satisfy Eq.~\eqref{eq:condition_3}. A simple choice is
\begin{equation}\label{eq:sufficient_3}
\mathbf{b}=\kappa\frac{\rho B_x\mathbf{B}_\perp}{c_a},
\qquad \kappa\in[0,2],
\end{equation}
which gives
\begin{equation*}
\left| \mathbf{d} \right|^2=(1-\kappa)^2B_x^2\left|\mathbf{B}_\perp \right|^2
\leq B_x^2\left|\mathbf{B}_\perp \right|^2 \leq AC.
\end{equation*}
Equations~\eqref{eq:sufficient_1}--\eqref{eq:sufficient_3} 
guarantee a nonnegative spectrum for the leading-order Chapman–Enskog viscosity operator. They provide a sufficient local dissipativity criterion, although they do not establish the full nonlinear stability and positivity properties of the associated relaxation system.

\subsection{Relation with the entropy}\label{app:entropy_1D}

To show the relation of the entropy with $\mathcal{M}$, we first derive the exact entropy balance satisfied by smooth solutions of the relaxation system at arbitrary $\tau$. Taking the dot product of the momentum and induction equations with $\mathbf{u}$ and $\mathbf{B}_\perp$, respectively, and using the mass conservation equation, we obtain
\begin{align*}
    &\frac{\partial}{\partial t}\left(\frac{\rho \left| \mathbf{u} \right|^2}{2}\right)
    +\frac{\partial}{\partial x}\left(u_x\frac{\rho \left| \mathbf{u} \right|^2}{2}\right)
    +\mathbf{u}\cdot\frac{\partial\boldsymbol{\pi}}{\partial x}=0,\\
    &\frac{\partial}{\partial t}\left(\frac{\left| \mathbf{B} \right|^2}{2}\right)
    +\frac{\partial}{\partial x}\left(u_x\frac{\left| \mathbf{B} \right|^2}{2}\right)
    +\left(\frac{\left| \mathbf{B} \right|^2}{2} - B_x^2 \right)\frac{\partial u_x}{\partial x}
    \\
    &-B_x\mathbf{B}_\perp\cdot\frac{\partial\mathbf{u}_\perp}{\partial x}=0,
\end{align*}
Subtracting these kinetic and magnetic energy balances from the total energy equation,
\begin{equation*}
    \frac{\partial\mathcal{E}}{\partial t}
    +\frac{\partial}{\partial x}(u_x\mathcal{E})
    +\frac{\partial}{\partial x}\left(\mathbf{u}\cdot\boldsymbol{\pi}\right)=0,
\end{equation*}
yields the internal energy equation
\begin{equation*}
    \rho D_t e
    +\left(\pi_x-\frac{\left| \mathbf{B} \right|^2}{2}+B_x^2\right)\frac{\partial u_x}{\partial x}
    +\left(\boldsymbol{\pi}_\perp+B_x\mathbf{B}_\perp\right)
    \cdot\frac{\partial\mathbf{u}_\perp}{\partial x}=0,
\end{equation*}
where $D_t\equiv\partial_t+u_x\partial_x$ denotes the material derivative. Using the Gibbs identity,
\begin{equation*}
    D_t e
    =T D_t s+\frac{p}{\rho^2}D_t \rho,
\end{equation*}
with $T>0$ being the temperature, together with mass conservation, we obtain the exact physical entropy balance
\begin{equation}
    \rho T\ D_t s
    =\left(\mathbf{Q}-\boldsymbol{\pi}\right)
    \cdot\frac{\partial\mathbf{u}}{\partial x}.
\end{equation}
Substituting the Chapman–Enskog expansion of $\boldsymbol{\pi}$ then gives
\begin{equation}
    \rho T D_t s
    =\tau\left(\frac{\partial\mathbf{u}}{\partial x}\right)^T
    \mathcal{M}
    \left(\frac{\partial\mathbf{u}}{\partial x}\right)
    +\mathcal{O}(\tau^2).
\end{equation}
Since $\mathcal{M}$ is symmetric, the conditions derived
above guarantee nonnegative entropy production at leading
order in $\tau$. This provides a thermodynamic interpretation
of the Chapman-Enskog dissipativity criterion.

\section{Extension to 2D ideal MHD}\label{app:bouchut2D}

\subsection{Relaxation system equations}

We propose a two-dimensional extension of the relaxation
system introduced by Bouchut et al.~\cite{Bouchut2007}
for ideal MHD. All quantities depend on $(x,y,t)$, but
the velocity and magnetic field retain their three
Cartesian components,
$\mathbf{u}=(u_x,u_y,u_z)^T$ and
$\mathbf{B}=(B_x,B_y,B_z)^T$.
Thus, $\partial_z=0$, although $u_z$ and $B_z$
need not vanish.

Throughout this section, indices $i,j\in\{x,y,z\}$
label vector components, whereas $n,k\in\{x,y\}$
label spatial directions. Accordingly, the differential
operator $\nabla$ is understood as
$(\partial_x,\partial_y,0)$.
With this convention, the fluid and magnetic stresses
entering the momentum fluxes can be collected into
the $3\times2$ matrix
\begin{equation}\label{eq:Q_2D}
    \mathsf{Q}_{in}=p^*\delta_{in}-B_iB_n,
    \qquad i=x,y,z,\quad n=x,y,
\end{equation}
or, explicitly,
\begin{equation}
    \mathsf{Q}=
    \begin{pmatrix}
        p^*-B_x^2 & -B_xB_y\\
        -B_yB_x   & p^*-B_y^2\\
        -B_zB_x   & -B_zB_y
    \end{pmatrix}.
\end{equation}
Its columns define the three-component stress vectors
$\mathbf{Q}^{(x)}$ and $\mathbf{Q}^{(y)}$, which enter
the momentum fluxes in the corresponding spatial
directions.

To construct the relaxation system, we first derive
the evolution equations for the stress components
$Q_{in}$. Following the approach of Bouchut et
al.~\cite{Bouchut2007}, these equations can be obtained
from the pressure and induction equations of ideal MHD.
For smooth adiabatic flows, the pressure satisfies
\begin{equation*}
   D_t p
    +\rho a^2\nabla\cdot\mathbf{u}=0,
\end{equation*}
where $D_t\equiv\partial_t+\mathbf{u}\cdot\nabla$. Taking the dot product of the induction equation with $\mathbf{B}$ and using $\nabla\cdot\mathbf{B}=0$ yields the magnetic energy balance
\begin{equation*}
   D_t \left( \frac{\left| \mathbf{B} \right|^2}{2} \right)
    -\mathbf{B}\cdot(\mathbf{B}\cdot\nabla)\mathbf{u}
    +\left| \mathbf{B} \right|^2\nabla\cdot\mathbf{u}=0,
\end{equation*}
Similarly, multiplying the $n$th component of the induction equation by $2B_n$ gives
\begin{equation*}
    D_tB_n^2
    -2B_n\mathbf{B}\cdot\nabla u_n
    +2B_n^2\nabla\cdot\mathbf{u}=0,
    \qquad n=x,y.
\end{equation*}
Combining these identities and recalling that $p^*=p+\left| \mathbf{B} \right|^2/2$, we obtain
\begin{equation}\label{eq:pBn2}
\begin{split}
   D_t \left(p^* - B_n^2 \right)
    &-\mathbf{B}\cdot(\mathbf{B}\cdot\nabla)\mathbf{u}
    +2B_n\mathbf{B}\cdot\nabla u_n\\
    &+\left(\rho a^2+\left| \mathbf{B} \right|^2-2B_n^2\right)
    \nabla\cdot\mathbf{u}=0,
\end{split}
\end{equation}
for $n=x,y$. 

The evolution equations for the magnetic tension components $-B_iB_n$, $i \neq n$, follow from the product rule,
\begin{equation*}
\frac{\partial}{\partial t}(-B_iB_n)
=-B_n\frac{\partial B_i}{\partial t}
-B_i\frac{\partial B_n}{\partial t}.
\end{equation*}
Substituting the corresponding components of the induction equation and using $\nabla\cdot\mathbf{B}=0$, we obtain
\begin{equation}\label{eq:BiBj}
D_t (-B_i B_n) + \mathbf{B}\cdot\left(B_i\nabla u_n+B_n\nabla u_i\right)
-2B_iB_n\nabla\cdot\mathbf{u}=0.
\end{equation}
Collecting the stress components into the vectors $\mathbf{Q}^{(n)}$~\eqref{eq:Q_2D}, Eqs.~\eqref{eq:pBn2} and~\eqref{eq:BiBj} can be written in terms of the stress vectors:
\begin{equation}\label{eq:dQdt}
D_t\mathbf{Q}^{(n)}
+\mathcal{A}^{(n)}\frac{\partial \mathbf{u}}{\partial x} + \mathcal{B}^{(n)}\frac{\partial \mathbf{u}}{\partial y}
=0.
\end{equation}

The matrices $\mathcal{A}^{(n)}$ and
$\mathcal{B}^{(n)}$ are $3\times3$ matrices whose
components can be expressed as
\begin{equation}
    \mathcal{A}^{(n)}_{ij}
    =\mathcal{C}^{(n,x)}_{ij},
    \qquad
    \mathcal{B}^{(n)}_{ij}
    =\mathcal{C}^{(n,y)}_{ij},
\end{equation}
where
\begin{equation}
\begin{split}
\mathcal{C}^{(n,k)}_{ij}=
    &(\rho a^2+\left| \mathbf{B} \right|^2)\delta_{in}\delta_{jk}
    -2B_iB_n\delta_{jk}\\
    &-\delta_{in}B_jB_k
    +B_iB_k\delta_{jn}
    +B_nB_k\delta_{ij}.
\end{split}
\end{equation}
The four coefficient matrices are explicitly
\begin{align}
    & \mathcal{A}^{(x)} = 
    \frac{1}{\rho}
    \begin{bmatrix}
        \rho^2 a^2 + \rho  \left| \mathbf{B}_{\perp x} \right|^2 & - \rho B_x  B_y & -\rho B_xB_z \\
        -\rho B_x B_y & \rho B_x^2 & 0 \\
        -\rho B_x B_z & 0 & \rho B_x^2
    \end{bmatrix},
    \\
& \mathcal{A}^{(y)} =
\begin{bmatrix}
    -B_xB_y & B_x^2 & 0 \\
    \rho a^2+B_z^2-B_y^2 & B_xB_y & -B_xB_z \\
    -2B_yB_z & B_xB_z & B_xB_y 
\end{bmatrix}, \\
& \mathcal{B}^{(x)} =
\begin{bmatrix}
    B_xB_y & \rho a^2+B_z^2-B_x^2 & -B_yB_z \\
    B_y^2 & -B_xB_y & 0 \\
    B_yB_z & -2B_xB_z & B_xB_y
\end{bmatrix}, \\
    & \mathcal{B}^{(y)} = 
    \frac{1}{\rho}\begin{bmatrix}
        \rho B_y^2 & -\rho B_x  B_y & 0\\
        -\rho B_x B_y & \rho^2 a^2 + \rho  \left| \mathbf{B}_{\perp y} \right|^2 & -\rho B_y B_z \\
        0 & -\rho B_y B_z & \rho B_y^2
    \end{bmatrix},
\end{align}
with $\mathbf{B}_{\perp x} = (B_y,B_z)^T$ and $\mathbf{B}_{\perp y} = (B_x,B_z)^T$.

Following the relaxation approach of Suliciu
\cite{suliciu1998thermodynamics} and Bouchut
et al.~\cite{Bouchut2007}, we introduce an auxiliary
stress matrix with the same dimensions as $\mathsf{Q}$,
\begin{equation}\label{eq:Pi}
    \mathsf{\Pi} =
    \begin{pmatrix}
        \pi_{xx} & \pi_{xy} \\
        \pi_{yx} & \pi_{yy} \\
        \pi_{zx} & \pi_{zy}
    \end{pmatrix}.
\end{equation}
Its columns, $\boldsymbol{\pi}^{(x)}$ and
$\boldsymbol{\pi}^{(y)}$, represent three-component
auxiliary stress vectors associated with the momentum
fluxes in the $x$- and $y$-directions, respectively.
They relax towards the corresponding physical stresses
$\mathbf{Q}^{(x)}$ and $\mathbf{Q}^{(y)}$.

We construct the relaxation system by applying the
one-dimensional Bouchut-type formulation separately
to the stress vectors associated with the $x$- and
$y$-fluxes, while retaining the original cross-direction
coupling terms. For each spatial direction $n=x,y$, we introduce
independent relaxation parameters
$(c_{a,n},c_{b,n},\mathbf{b}^{(n)})$, where
$\mathbf{b}^{(n)}$ is a two-component vector associated
with the magnetic field transverse to that direction.
The modified coefficient matrices are constructed
through the formal substitutions
\begin{equation}\label{eq:replacements}
\begin{split}
    \rho a &\longrightarrow c_{b,n},\\
    \sqrt{\rho}\,B_n &\longrightarrow c_{a,n},\\
    \sqrt{\rho}\,\mathbf{B}_{\perp n}
        &\longrightarrow \mathbf{b}^{(n)},
\end{split}
\qquad n=x,y,
\end{equation}
These substitutions specify the structure of the
relaxation matrices, without fixing the numerical
values of the parameters. The latter are constrained
by the dissipativity conditions derived in the
following subsection.

We then apply the one-dimensional relaxation formulation introduced above to each stress vector in the direction of its associated momentum flux. 
For the Chapman-Enskog analysis we use the unmodulated
relaxation time $\tau$ (the Results subsection uses the
selective time $\tau^*=\tau(1-\lambda)$ in the corresponding
residuals).
That is, $\boldsymbol{\pi}^{(x)}$ and $\boldsymbol{\pi}^{(y)}$ evolve according to the following PDEs:
\begin{align}
D_t\boldsymbol{\pi}^{(x)}
+\tilde{\mathcal{A}}^{(x)}
    \frac{\partial\mathbf{u}}{\partial x}
+\mathcal{B}^{(x)}
    \frac{\partial\mathbf{u}}{\partial y}
&=\frac{1}{\tau}
    \left(\mathbf{Q}^{(x)}
    -\boldsymbol{\pi}^{(x)}\right),
\label{eq:relax_x_2D}\\
D_t\boldsymbol{\pi}^{(y)}
+\mathcal{A}^{(y)}
    \frac{\partial\mathbf{u}}{\partial x}
+\tilde{\mathcal{B}}^{(y)}
    \frac{\partial\mathbf{u}}{\partial y}
&=\frac{1}{\tau}
    \left(\mathbf{Q}^{(y)}
    -\boldsymbol{\pi}^{(y)}\right).
\label{eq:relax_y_2D}
\end{align}

The modified matrices $\tilde{\mathcal{A}}^{(x)}$
and $\tilde{\mathcal{B}}^{(y)}$ retain the structure
of the corresponding one-dimensional relaxation matrices,
with separate parameters for each spatial direction:
\begin{align}
    \tilde{\mathcal{A}}^{(x)} =
    \frac{1}{\rho}\begin{bmatrix}
        c_{b,x}^2 + |\mathbf{b}^{(x)}|^2
        & -c_{a,x}b_y^{(x)}
        & -c_{a,x}b_z^{(x)} \\
        -c_{a,x}b_y^{(x)}
        & c_{a,x}^2
        & 0 \\
        -c_{a,x}b_z^{(x)}
        & 0
        & c_{a,x}^2
    \end{bmatrix}, \\
    \tilde{\mathcal{B}}^{(y)} =
    \frac{1}{\rho}\begin{bmatrix}
        c_{a,y}^2
        & -c_{a,y}b_x^{(y)}
        & 0 \\
        -c_{a,y}b_x^{(y)}
        & c_{b,y}^2 + |\mathbf{b}^{(y)}|^2
        & -c_{a,y}b_z^{(y)} \\
        0
        & -c_{a,y}b_z^{(y)}
        & c_{a,y}^2
    \end{bmatrix}.
\end{align}

\subsection{2D stability criteria}

Following the one-dimensional analysis, we perform a
Chapman--Enskog expansion of the two auxiliary stress
vectors for small relaxation times,
\begin{equation}
    \boldsymbol{\pi}^{(n)}
    = \mathbf{Q}^{(n)}
    + \tau\boldsymbol{\pi}^{(n,1)}
    + \mathcal{O}(\tau^2),
    \qquad n=x,y.
\end{equation}
Substituting these expansions into
Eqs.~\eqref{eq:relax_x_2D} and
\eqref{eq:relax_y_2D}, and using the zeroth-order
stress equations~\eqref{eq:dQdt}, we obtain
\begin{align}
    \boldsymbol{\pi}^{(x)}
    &= \mathbf{Q}^{(x)}
    - \tau\mathcal{M}_x
      \frac{\partial\mathbf{u}}{\partial x}
    + \mathcal{O}(\tau^2),\\
    \boldsymbol{\pi}^{(y)}
    &= \mathbf{Q}^{(y)}
    - \tau\mathcal{M}_y
      \frac{\partial\mathbf{u}}{\partial y}
    + \mathcal{O}(\tau^2),
\end{align}
where
\begin{equation}
    \mathcal{M}_x
    = \tilde{\mathcal{A}}^{(x)}
           -\mathcal{A}^{(x)},
    \qquad
    \mathcal{M}_y
    = \tilde{\mathcal{B}}^{(y)}
           -\mathcal{B}^{(y)}.
\end{equation}
The cross-direction terms cancel at this order
because their coefficients are left unchanged in
the relaxation equations. Consequently, the
leading-order dissipative corrections depend only
on the velocity gradients along the corresponding
spatial directions.

Explicitly, the two matrices are
\begin{align}
    & \mathcal{M}_x =
    \begin{bmatrix}
        A^{(x)} & d^{(x)}_y &  d^{(x)}_z \\
        d^{(x)}_y & C^{(x)} & 0 \\
        d^{(x)}_z & 0 & C^{(x)}
    \end{bmatrix}, \\
    & \mathcal{M}_y =
    \begin{bmatrix}
        C^{(y)} & d^{(y)}_x  & 0 \\
        d^{(y)}_x  &  A^{(y)}&  d^{(y)}_z \\
        0 & d_z^{(y)} & C^{(y)}
    \end{bmatrix}.
\end{align}
where
\begin{align}
A^{(n)}
&= \frac{c_{b,n}^2+|\mathbf{b}^{(n)}|^2}{\rho}
   -\left(\rho a^2+|\mathbf{B}_{\perp n}|^2\right),
\\
C^{(n)}
&= \frac{c_{a,n}^2}{\rho}-B_n^2,
\\
\mathbf{d}^{(n)}
&= B_n\mathbf{B}_{\perp n}
   -\frac{c_{a,n}\mathbf{b}^{(n)}}{\rho},
\qquad n=x,y.
\end{align}
Here, $\mathbf{d}^{(x)}=(d_y^{(x)},d_z^{(x)})^T$
and $\mathbf{d}^{(y)}=(d_x^{(y)},d_z^{(y)})^T$,
with the transverse magnetic field vectors defined
as in the preceding subsection.

We now examine the entropy production associated with
the proposed relaxation system. As in the one-dimensional
case, the auxiliary stresses enter the momentum fluxes,
while the corresponding energy flux in direction $n$
is given by
$\mathcal{E}u_n+\mathbf{u}\cdot\boldsymbol{\pi}^{(n)}$.
Following the derivation of Sec.~\ref{app:entropy_1D},
we obtain the exact physical entropy balance
\begin{equation}
    \rho T D_t s
    =
    \left(\mathbf{Q}^{(x)}
    -\boldsymbol{\pi}^{(x)}\right)
    \cdot\frac{\partial\mathbf{u}}{\partial x}
    +
    \left(\mathbf{Q}^{(y)}
    -\boldsymbol{\pi}^{(y)}\right)
    \cdot\frac{\partial\mathbf{u}}{\partial y},
\end{equation}
valid for smooth solutions satisfying
$\nabla\cdot\mathbf{B}=0$ at arbitrary relaxation time.

Substituting the Chapman--Enskog expansions yields
\begin{equation}
\begin{split}
    \rho T D_t s
    ={}&
    \tau
    \left(\frac{\partial\mathbf{u}}{\partial x}\right)^T
    \mathcal{M}_x
    \left(\frac{\partial\mathbf{u}}{\partial x}\right)
    \\
    &+
    \tau
    \left(\frac{\partial\mathbf{u}}{\partial y}\right)^T
    \mathcal{M}_y
    \left(\frac{\partial\mathbf{u}}{\partial y}\right)
    +\mathcal{O}(\tau^2).
\end{split}
\end{equation}

An important feature of the direction-wise relaxation
construction is the absence of mixed contributions
between the $x$- and $y$-velocity gradients at this
order. Consequently, positive semidefiniteness of
both $\mathcal{M}_x$ and $\mathcal{M}_y$ is sufficient
to guarantee nonnegative entropy production at
leading order in $\tau$.
A convenient set of sufficient conditions is
\begin{align}
c_{b,n}^2+|\mathbf{b}^{(n)}|^2
&\geq \rho^2a^2+\rho \left| \mathbf{B} \right|^2,
\label{eq:sufficient_2D_1}\\
c_{a,n}^2
&\geq \rho \left| \mathbf{B} \right|^2,
\label{eq:sufficient_2D_2}\\
\mathbf{b}^{(n)}
&=\kappa_n
\frac{\rho B_n\mathbf{B}_{\perp n}}{c_{a,n}},
\qquad 0\leq\kappa_n\leq2,
\label{eq:sufficient_2D_3}
\end{align}
for both $n=x,y$.

Indeed, the first two inequalities imply
\begin{equation}
A^{(n)}\geq B_n^2,
\qquad
C^{(n)}\geq|\mathbf{B}_{\perp n}|^2,
\end{equation}
while the third gives
\begin{equation}
|\mathbf{d}^{(n)}|^2
=(1-\kappa_n)^2 B_n^2
|\mathbf{B}_{\perp n}|^2
\leq A^{(n)}C^{(n)}.
\end{equation}
Therefore, both $\mathcal{M}_x$ and $\mathcal{M}_y$
are positive semidefinite.

\bibliography{aipsamp}

\end{document}